\documentclass[10pt,conference]{IEEEtran}
\IEEEoverridecommandlockouts
\usepackage{cite}
\usepackage{amsmath,amssymb,amsfonts}
\usepackage{algorithmic}
\usepackage{graphicx}
\usepackage{textcomp}
\usepackage{xcolor}
\usepackage[font=small]{caption}
\usepackage{booktabs}
\usepackage{multirow}
\usepackage{makecell}
\usepackage{url}
\usepackage{tikz}
\usetikzlibrary{positioning,arrows.meta,fit,backgrounds,calc}
\def\BibTeX{{\rm B\kern-.05em{\sc i\kern-.025em b}\kern-.08em
    T\kern-.1667em\lower.7ex\hbox{E}\kern-.125emX}}

\usepackage{fancybox}
\newenvironment{summarybox}%
{\begin{center}\noindent\begin{Sbox}\begin{minipage}{0.96\columnwidth}}%
{\end{minipage}\end{Sbox}\fbox{\TheSbox}\end{center}}

\begin{document}

\title{Method-Level Bug Prediction: How Far Are We?}





\author{\IEEEauthorblockN{Md Nahidul Islam Opu}
\IEEEauthorblockA{
\textit{Dept. of Computer Science} \\
\textit{University of Manitoba} \\
Winnipeg, Manitoba, Canada \\
opumni@myumanitoba.ca}
\and
\IEEEauthorblockN{Md. Masud Mazumder}
\IEEEauthorblockA{
\textit{Dept. of Computer Science} \\
\textit{University of Manitoba} \\
Winnipeg, Manitoba, Canada \\
mazumdmm@myumanitoba.ca}
\and
\IEEEauthorblockN{Muhammad Asaduzzaman}
\IEEEauthorblockA{\textit{Dept. of Computer Science} \\
\textit{University of Windsor} \\
Windsor, Ontario, Canada \\
masaduzz@uwindsor.ca}
\and
\IEEEauthorblockN{Shaiful Chowdhury}
\IEEEauthorblockA{
\textit{Dept. of Computer Science} \\
\textit{University of Manitoba} \\
Winnipeg, Manitoba, Canada \\
Shaiful.Chowdhury@umanitoba.ca}
}

\maketitle

\begin{abstract}
Software bugs are costly to locate and fix, making method-level bug prediction (MLBP) an appealing approach to identifying defect-prone methods and reducing developer effort. Progress in MLBP has been hindered by three persistent challenges: inaccurate bug labels, unrealistic evaluation, and reliance on hand-crafted features. We revisit MLBP at scale across 100 open-source Java projects by addressing all three challenges within a unified pipeline. We clean labels through LLM-based untangling, producing \emph{Noisy} and \emph{Less-Noisy} dataset variants; enrich metric-based features with source-code embeddings; and evaluate under two realistic settings: \textit{Inception}, predicting defects at method introduction, and \textit{Evolution}, predicting defects as methods evolve.
Cleaner labels show statistically significant improvement in inception-time prediction, lifting MCC from 0.13 to 0.16, with smaller but consistent gains in the evolution setting. Fused embeddings push validation MCC and buggy-class F1 to 0.26 and 0.29 at inception, but the gains do not survive testing. With severe class imbalance and weak cross-project generalization, the best model in the inception setting reaches only 0.18 MCC. In the evolution setting, embeddings perform worse than the tabular baseline (0.12 vs. 0.15). Even with cleaner labels and richer features, no model exceeds an MCC of 0.224 on held-out data, and MLBP remains far from practical use. Closing this gap likely requires learning methods designed for extreme class imbalance and per-project adaptation.
\end{abstract}

\begin{IEEEkeywords}
bug prediction, code embeddings, tangled changes, fusion model, code metrics
\end{IEEEkeywords}

\section{Introduction}

Software maintenance is the most expensive and longest-running phase of the software development lifecycle, often exceeding the initial development cost~\cite{erlikh2000leveraging}. Bug detection and resolution alone consume 50–70\% of the total cost~\cite{wang2022bugpre}, and bugs were estimated to cause \$1.7~trillion in losses in a single year~\cite{scott2018report}. Undetected bugs degrade user experience~\cite{bavota2015impact} and can be life-threatening in safety-critical systems~\cite{fisher2020boeing}. Predicting them, therefore, has long been a classic, heavily studied problem and is central enough to the field to be called the ``prince of empirical software engineering research"~\cite{lanza2016tragedy}.


Bug prediction has been studied at several levels of granularity: commit, file, class, method, and line~\cite{zimmermann2007predicting, alsolai_predicting_2018, basili1996validation, bell_does_2011, gil_correlation_2017, sun_boosting_2025, yin_line-level_2025}. Coarse levels of granularity are of limited practical use because a single buggy file or class can span thousands of lines, leaving little for a developer to act on~\cite{chowdhury2024method, zimmermann2007predicting}. Commit-level, just-in-time prediction is the established finer-grained alternative~\cite{kamei2013largescale}, yet commits are often only partially defective: almost 43\% of buggy commits mix buggy and clean files~\cite{pascarella2019finegrained}. Line-level prediction is the finest granularity but unreliable, since a line’s bugginess often depends on its surrounding context, and similar lines can appear in both buggy and clean code~\cite{pornprasit2021jitline, wattanakriengkrai2022predicting}. Method-level bug prediction (MLBP) occupies the practical middle ground. A method is coarse enough to be self-contained, yet fine enough to localize a fault~\cite{giger2012method}, and developers prefer it most when acting on predictions~\cite{wan2020perceptions, chowdhury2024method}.

MLBP has a long research history and was widely considered a largely solved problem, as earlier studies reported very high accuracy~\cite{ferenc2020automatically, shippey2016so, mo2022exploratory}, but this success did not survive rigorous evaluation. Pascarella et al.~\cite{pascarella2020negative} and Chowdhury et al.~\cite{chowdhury2024method} attributed this inflated accuracy mainly to unrealistic k-fold cross-validation, which in time-sensitive settings such as MLBP, lets future data leak into training~\cite{jimenez2019importance, bangash2020time}. Under realistic time-sensitive evaluation, these studies~\cite{pascarella2020negative, chowdhury2024method} found that existing approaches~\cite{ferenc2020automatically, giger2012method, hata2012bug, menzies2007data, mo2022exploratory, shippey2016so} perform close to random guessing. Method-level bug prediction therefore remains an open problem.

Besides unrealistic evaluation, Chowdhury et al.~\cite{chowdhury2024method} identified \emph{tangled changes} as a major obstacle to label quality. MLBP datasets are usually built by finding bug-fix commits with keyword-based techniques~\cite{ray2016naturalness, chowdhury2024method, bird2009fair} and labeling every method those commits change as buggy. Because fix commits often bundle unrelated changes, such as refactoring or new features, many clean methods end up labeled buggy. An estimated 7--20\% of bug fixes are tangled, and at the file level they cause at least 16.6\% of source files to be mislabeled as buggy~\cite{herzig2013impact, herzig2016impact}. Building on this, our prior work showed that large language models (LLMs) can untangle commits at the method level~\cite{opu2025llm}, but it did not evaluate whether this untangling actually improves MLBP.

Prior work also relied primarily on shallow \emph{hand-crafted} features, such as code and change metrics~\cite{giger2012method, pascarella2020negative, ferenc2020automatically, hata2012bug, menzies2007data, shippey2016so}, which ignore code semantics~\cite{mo2022exploratory}. Transformer-based models such as CodeBERT~\cite{feng2020codebert} learn semantic representations of code, and learned features have outperformed hand-crafted ones in file-level defect prediction~\cite{wang2016automatically}. Such representations, however, have not yet been applied to method-level bug prediction or combined with hand-crafted features.

We therefore ask how well method-level bug prediction performs when all these limitations are addressed together. To our knowledge, ours is the first large-scale study to do so in a single method-level pipeline. We make three contributions: first, we construct higher-quality datasets by following the labeling scheme of Chowdhury et al.~\cite{chowdhury2024method} with the LLM-based untangling from our previous work~\cite{opu2025llm}. Second, we evaluate two realistic prediction settings: \textit{Inception}, which predicts a method's bug-proneness using only information available at its introduction, and \textit{Evolution}, which predicts bug-proneness across method versions using both project-wise and temporal splits. Third, we incorporate semantic code embeddings (Qwen3-Embedding-8B) and fuse them with hand-crafted features in a fusion network. Our study covers 100 open-source Java projects, for which we collect code, change history, bug history, developer metrics, and embeddings. This paper is organized around two research questions: 

\noindent\textbf{RQ1. Can we predict whether a method is buggy at its inception?} We predict whether a method will ever become buggy using only features available when it is introduced. Untangling improves MCC from 0.13 to 0.16 and F1-Buggy by 0.02, while adding fused code embeddings further increases MCC to 0.18 and F1-Buggy by 0.06. However, with only 2.56\% Buggy methods in the test set, an MCC of 0.18 remains too low for practical use, indicating that inception-time bug prediction is still an open problem.

\noindent\textbf{RQ2. Can we predict whether a method is buggy at each stage of its evolution?} We predict the bug status of every method version over time. Untangling provides modest gain, but code embeddings do not outperform the tabular baseline (MCC 0.12 vs. 0.15). In the project-disjoint setting, the best MCC is only 0.15, whereas a temporal split improves it to 0.224. Still, it evaluates an easier within-project prediction scenario rather than generalization to unseen projects.

Across both settings, we address the three main challenges of method-level bug prediction---inaccurate labeling, unrealistic evaluation, and shallow features---yet MLBP remains far from solved. Our results point to severe class imbalance and poor cross-project generalization as the primary remaining bottlenecks. Cleaner labels or richer features alone are unlikely to close this gap; future work should instead focus on imbalance-aware learning and project-specific adaptation. To support future research, we release our datasets and code.\footnote{\url{https://zenodo.org/records/25397202}}
\section{Related Work and Motivation}
\label{sec:related}

In this section, we discuss prior studies on method-level bug prediction and how they motivated this research.

\subsection{Method-Level Bug Prediction and Prediction Granularity}
\label{sec:rw-method}

Bug prediction has historically operated at the file or module level~\cite{alsolai_predicting_2018, basili1996validation, bell_does_2011, gil_correlation_2017, nagappan2005use, zhou2010ability, zimmermann2007predicting}, which is too expensive to act on, leaving developers searching for the buggy code~\cite{pascarella2020negative,ray2016naturalness}. A finer granularity, such as line-level, is a natural alternative~\cite{kamei2016defect}, but they suffer because many lines look alike by chance~\cite{steidl2014incremental, servant2017fuzzy}, and a line's bugginess often depends on its surrounding context~\cite{pornprasit2021jitline, wattanakriengkrai2022predicting}. Method-level prediction sits between these extremes and has drawn wide attention~\cite{ferenc2020automatically, giger2012method, hata2012bug, menzies2007data, mo2022exploratory, shippey2016so, pascarella2018reevaluating, chowdhury2024method}. Giger et al.\ proposed the first \emph{method-level} model and reported precision and recall above 80\% on 21 Java systems~\cite{giger2012method}. Pascarella et al.\ reproduced these models and found accuracy held within a release but collapsed under cross-release evaluation~\cite{pascarella2018reevaluating}, later sharpened into an explicit negative finding~\cite{pascarella2020negative}. Subsequently, Chowdhury et al.~\cite{chowdhury2024method} confirmed that labeling noise, concept drift, unrealistic evaluation, and project dissimilarity keep the task open. Most prior work scores a method once at a fixed point in its history, i.e., the \emph{inception} view isolated in RQ1. Few treat bug-proneness as evolving rather than fixed. Wang et al.'s continuous bug-prediction setup~\cite{wang2021continuous}, which trains on chronological versions, is the closest prior work to our Evolution family. A version-to-version GNN model~\cite{wang2022bugpre} similarly captures dependencies across successive versions to reduce false positives. However, none combine version awareness, noise reduction, and realistic splitting—gaps addressed by our Evolution family.

\subsection{Bug Labeling: Keyword Heuristics and Tangled Changes}
\label{sec:rw-labeling}

Supervised bug prediction is only as reliable as its labels, and automated labeling is inherently noisy. Methods are typically marked buggy if modified in a bug-fix commit, identified via keyword matching in commit messages. The SZZ algorithm formalized this idea \cite{sliwerski2005when} and was refined by several variants \cite{kim2006automatic, dacosta2017framework}. However, keyword sets vary across studies~\cite{gil_correlation_2017, spadini2018relation, ray2016naturalness}, introducing substantial noise~\cite{chowdhury2024method, bird2009fair}. We adopt Chowdhury et al.'s improved scheme, which combines multiple keyword sources~\cite{chowdhury2024method}.

Beyond keyword noise, another major source is tangled changes, where bug fixes are mixed with unrelated edits. Herzig and Zeller reported that many fixes are tangled~\cite{herzig2013impact}, and untangling them improves prediction~\cite{herzig2016impact}. Subsequent work proposed untangling methods ranging from commit-time detection~\cite{kirinuki2014hey}, IDE-interaction methods~\cite{dias2015untangling}, to program-dependence approaches~\cite{partachi2020flexeme}. In our prior work, we introduced an LLM-based approach for method-level untangling that improved dataset quality and metric separability~\cite{opu2025llm}. We use this approach to construct our \textit{Less-Noisy} dataset variants.

\subsection{Code, Change, and Developer Metrics}
\label{sec:rw-features}

Bug prediction models use code metrics~\cite{basili1996validation, ferenc2020automatically, gil_correlation_2017,nagappan2006mining, zimmermann2007predicting, chowdhury2024method}, developer metrics~\cite{dinucci2018developer, shin2011evaluating}, and change metrics~\cite{shivaji2012reducing, moser2008analysis, graves2000predicting, chowdhury2025good}. Code metrics quantify intrinsic complexity; e.g., McCabe's cyclomatic complexity~\cite{mccabe1976complexity} counts a method's independent paths, reflecting testability and maintainability. The Chidamber and Kemerer suite extended this to object-oriented design~\cite{chidamber1994metrics} and has been reported as predictive~\cite{basili1996validation, gyimothy2005empirical}. While static metrics support learnable predictors~\cite{menzies2007data}, their limits remain debated~\cite{dambros2010extensive}, though this debate weakens at the method level~\cite{landman2014empirical, chowdhury2022revisiting}. Chowdhury et al. showed that code-metric distributions differ across method sizes and that unchanged methods are unlikely to change after 2 years \cite{chowdhury2022method}.

Change metrics measure how code evolves. Graves et al.\ found that change history often outperforms product metrics for fault prediction~\cite{graves2000predicting}, supported by churn-based measures~\cite{nagappan2005use, moser2008analysis}. Rahman et al.\ similarly observed that the predictive power of code metrics plateaus as a project evolves~\cite{rahman2013how}. Developer metrics attribute risk to authorship; e.g., low ownership correlates with higher defect rates~\cite{bird2011dont}, while focused developers introduce fewer errors~\cite{dinucci2018developer}. However, no single metric family consistently dominates~\cite{hall2012systematic, radjenovic2013software}. 

\subsection{Learned Code Representations}
\label{sec:rw-embeddings}

A parallel line of work learns representations directly from source code. Aladics et al.'s Doc2Vec and Qu and Yin's extended node2vec, both source code representations, outperformed traditional metrics-based models~\cite{aladics2021bug, qu2021evaluating}. Other studies incorporated auxiliary signals, e.g., Huo et al. introduced CAP-CNN~\cite{huo2018learning} to embed comments with code, and Wang et al.\ showed that deep belief network features can outperform hand-crafted metrics~\cite{wang2016automatically}. More recently, pre-trained models like CodeBERT~\cite{feng2020codebert}, and LLM-based representations have shown strong effectiveness in defect prediction~\cite{zhao2025empirical}.

Rather than replacing metrics, an emerging trend is to fuse them with learned embeddings. Ni et al.\ combined change metrics with CodeBERT embeddings for just-in-time defect prediction \cite{ni2022best}, and recent work explores gated or hybrid fusion of semantic and structural features \cite{abdu2024semantic, mehta2025nested}. However, such fusion has not yet been tested at the method level, and we address this through a two-tower fusion classifier.

\subsection{Realistic and Temporal Evaluation}
\label{sec:rw-evaluation}

Evaluation design strongly affects whether reported accuracy holds in practice. Random k-fold cross-validation, widely used in prior work~\cite{zimmermann2007predicting, alsolai_predicting_2018, basili1996validation, bell_does_2011, gil_correlation_2017, sun_boosting_2025, yin_line-level_2025}, can leak future information and inflate performance. Pascarella et al.\ showed that inter-release evaluation drops method-level performance to near random~\cite{pascarella2020negative}. Chowdhury et al.\ likewise argued for time-sensitive evaluation as a precondition for credible MLBP\cite{chowdhury2024method}, and recommended a ``train on the past, predict the future" protocol or a project-wise split where all of a project's data falls into a single set. Practitioner surveys also confirm that realistic evaluation is the key need~\cite{kamei2016defect, wan2020perceptions}. This motivates our project-wise split and the RQ2 version-wise temporal split.

Building on these gaps, we adopt the open-source Java corpus and labeling lineage of~\cite{chowdhury2024method} and extend our LLM-based untangling approach~\cite{opu2025llm} to a dataset-scale setting. We study two underexplored research questions in method-level prediction: defect predictability at inception and across evolution. For both, we evaluate three methodological treatments: noise reduction, learned embeddings, and evaluation under both project-wise and temporal data splits. To the best of our knowledge, this is the first method-level study to combine all three in a unified framework.
\section{Methodology}
\label{sec:method}

\begin{figure*}
    \centering
    \includegraphics[width=0.8\linewidth]{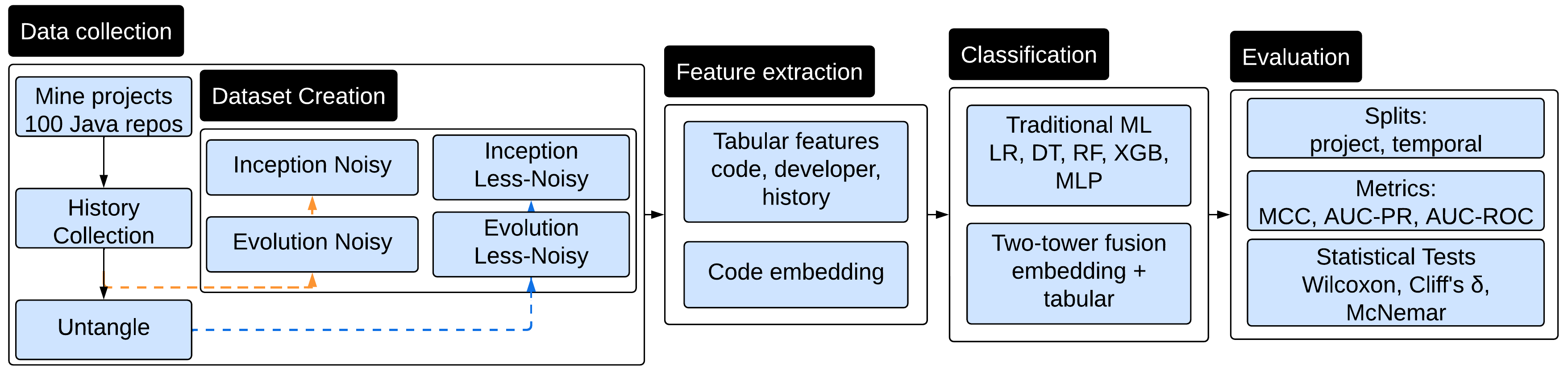}
     \caption{Method-level bug prediction pipeline. The pipeline comprises four phases: (1) data collection, which constructs four datasets (Inception/Evolution $\times$ Noisy/Less-Noisy); (2) feature extraction using software metrics and code embeddings; (3) classification with a two-tower fusion network and traditional baselines; and (4) evaluation under project and temporal splits using imbalance-aware metrics.}
  \label{fig:pipeline}
\end{figure*}

Fig.~\ref{fig:pipeline} illustrates our four-phase pipeline: data collection, feature extraction, classification, and evaluation. We describe each phase in detail below.

\subsection{Data Collection}
\label{sec:method-dataset}

\subsubsection{Project Selection}
\label{sec:method-selection}
Building an MLBP dataset requires accurate method histories. The state-of-the-art tool for collecting them, HistoryFinder~\cite{islam2025historyfinder} (Section~\ref{sec:method-history}), supports only Java. We therefore focus on open-source Java projects, which also aligns with prior MLBP studies~\cite{giger2012method, mo2022exploratory, ferenc2020automatically, pascarella2020negative, chowdhury2024method}. We start from the 49 open-source Java projects of Chowdhury et al.~\cite{chowdhury2024method} and mine 51 additional repositories from GitHub, bringing the total to 100. To collect new projects, we queried the GitHub REST API via the PyGitHub library\footnote{\url{https://github.com/PyGithub/PyGithub}, last accessed 18/12/2026} following established best practices for mining GitHub data~\cite{kalliamvakou2014promises}. We retrieved the 1,000 most starred repositories and applied a series of filters. To reflect contemporary practice, we retained only repositories created within the last 15 years and active within the past year, excluding templates, archived repositories, and forks through the corresponding API parameters. To ensure a substantial and representative Java codebase, we further required at least 2,000 commits and 95\% Java composition. Table~\ref{tab:projects_sample} shows a sample of the projects and their properties. The full list is available in our replication package.

\begin{table}[htbp]
\caption{Sample of studied subject systems spanning the range of popularity and size.}
\label{tab:projects_sample}
\resizebox{\columnwidth}{!}{
    \begin{tabular}{lccccr}
    \toprule
    Project & \# Stars & \# Forks & \# Commits & \# Methods & Snapshot \\
    \midrule
    spring-boot & 79,791 & 41,839 & 59,538 & 45,247 & \texttt{f8f1da6} \\
    MPAndroidChart & 38,212 & 9,054 & 2,072 & 1,914 & \texttt{9c7275a} \\
    Hystrix & 24,460 & 4,715 & 2,121 & 4,924 & \texttt{5ce3bc5} \\
    dagger & 17,687 & 2,040 & 4,566 & 6,489 & \texttt{f9deeef} \\
    auto & 10,547 & 1,212 & 2,052 & 2,620 & \texttt{8a2b2d0} \\
    junit4 & 8,530 & 3,283 & 2,518 & 3,839 & \texttt{71c33ce} \\
    MinecraftForge & 7,483 & 2,796 & 9,002 & 5,493 & \texttt{07f6499} \\
    \bottomrule
    \end{tabular}
}
\end{table}

\subsubsection{History Collection}
\label{sec:method-history}
For each project, we construct the version history of every method using HistoryFinder~\cite{islam2025historyfinder}, which tracks a method across commits by string and structural similarity, correctly handling renames and moves. This produces an ordered list of commits per method, which is the basis for deriving labels and the change history of methods for our dataset. We restrict our analysis to source-code methods by dropping obvious test and demo methods located in the \textit{test} or \textit{example(s)} folder based on Java naming conventions.

\subsubsection{Dataset Creation}
\label{sec:method-creation}
Each method, or method version, is assigned one of two labels: \textit{Buggy} or \textit{NotBuggy}. We produce four datasets along two orthogonal axes: two families that differ in prediction granularity (\textit{Inception} and \textit{Evolution}) and, within each family, two noise variants (\textit{Noisy} and \textit{Less-Noisy}). We first describe the base labeling rules shared by all four, then explain how the noise variants and families are derived.

\paragraph{Base Labeling Rules}
We follow the keyword-based labeling approach of Chowdhury et al.~\cite{chowdhury2024method}, who identified limitations in earlier keyword sets introducing noise and proposed a more accurate alternative. A commit is treated as a bug-fix commit when its message contains one or more keywords, such as \textit{bug}, \textit{fix}, or \textit{error}. Every method touched by such a commit is assumed to carry a bug in its immediately preceding version and is labeled \textit{Buggy}. Prior works typically label a method \textit{NotBuggy} if it has never appeared in a bug-fix commit~\cite{giger2012method, mo2022exploratory}. Chowdhury et al.~\cite{chowdhury2024method} argued against this, showing that recently introduced methods often have not had enough time for defects to be discovered and fixed. We, therefore, adopt a conservative five-year observation window: a method is labeled \textit{NotBuggy} only if it has not participated in any bug-fix commit and is at least five years old.

\paragraph{Noise Variants - \textit{Noisy} and \textit{Less-Noisy}}
Applying the keyword-based rule directly produces the Noisy dataset, in which every method touched in a bug-fix commit is labeled Buggy, even when the fix is tangled with unrelated modifications~\cite{herzig2013impact}. We address this by applying our LLM-based untangling approach~\cite{opu2025llm} to determine whether each modified method actually contributes to the bug fix. Given the high computational cost of LLM-based untangling, we use the open-weight \textit{GPT-OSS-20B} model~\cite{agarwal2025gpt}, which in our prior study~\cite{opu2025llm} performed comparably to proprietary LLMs at substantially lower cost. Relabeling with the untangling process produces the \textit{Less-Noisy} dataset, which removes incorrectly marked \textit{Buggy} instances. Consequently, the \textit{Less-Noisy} variant contains fewer \textit{Buggy} samples than its \textit{Noisy} counterpart. 


\begin{figure}[h]
    \centering
    \includegraphics[width=0.95\linewidth]{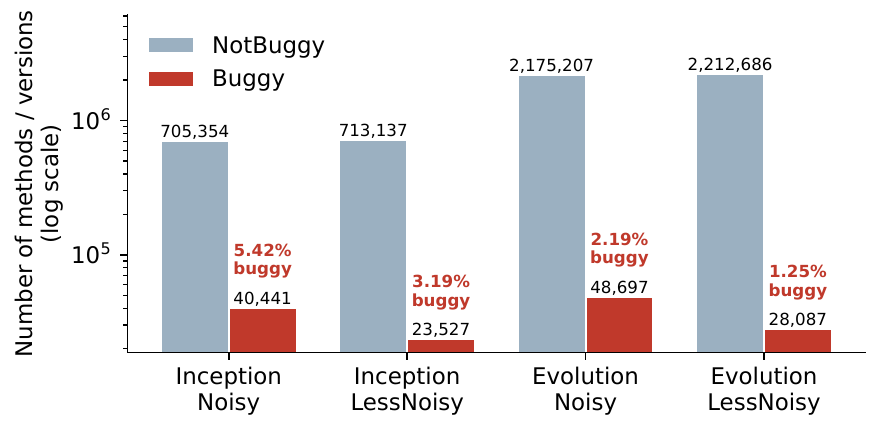}
    \caption{Number of NotBuggy and Buggy methods, and the percentage of buggy methods. We further resample all the datasets so that both variants in a family have the same number of samples.}
    \label{fig:class-distribution}
\end{figure}

\paragraph{Dataset Families - \textit{Inception} and \textit{Evolution}}
The two families apply the rules above at different granularities. In the \textbf{Inception} family, each method contributes its first version whose label reflects the method's entire lifetime: \textit{Buggy} if it was ever modified in a bug-fix commit and \textit{NotBuggy} only if it was never touched in a bug-fix commit and is at least five years old. In the \textbf{Evolution} family, each version of a method contributes as a separate instance. A version is \textit{Buggy} if the immediately following modification occurs in a bug-fix commit—meaning that version is what the fix corrected. However, a version is \textit{NotBuggy} only if neither it nor any of its later versions is involved in a bug-fix commit and at least five years of project history follow it. Fig.~\ref{fig:class-distribution} shows the resulting class distributions across all four datasets.

Because our experiments directly compare models trained on the \textit{Noisy} and \textit{Less-Noisy} variants, differences between them could confound the results. We therefore perform project-wise sampling so that, for each project, both variants contain identical numbers of \textit{Buggy} and \textit{NotBuggy} instances. The class counts match, but the instances themselves differ. Sampling by project also lets us compare the two datasets project by project.

\subsection{Feature Extraction}
\label{sec:method-features}
Each labeled instance, a method in the \textit{Inception} family or a method version in the \textit{Evolution} family, is represented by two complementary modalities: a block of \emph{tabular} features that summarize the method numerically and a \emph{code embedding} vector that captures its source-level semantics. Table~\ref{tab:features} lists the feature sources and the family each one is available to.
 
\begin{table}[h]
  \centering
  \caption{Feature sources and their availability.}
  \label{tab:features}
  \resizebox{\columnwidth}{!}{
  \begin{tabular}{@{}llcc@{}}
    \toprule
    Source & Example features & Inception & Evolution\\
    \midrule
    Code metrics   & SLOC, McCabe, fan-out                 & \checkmark & \checkmark\\
    Developer      & \#unique devs, contribution counts    & \checkmark & \checkmark\\
    Change history & edit distance, diff size, recency      &            & \checkmark\\
    Bug history    & time since last bug, last-fix distance &            & \checkmark\\
    Code embedding & Qwen3-Embedding-8B (4096-d)      & \checkmark & \checkmark\\
    \bottomrule
  \end{tabular}
  }
\end{table}

\subsubsection{Tabular Features}
\label{sec:method-tabular}
We extract four categories of features motivated by the prior studies~\cite{kamei2013largescale, shin2011evaluating, rahman2013how, chowdhury2025good, bird2009fair}.

\paragraph{Code metrics} These features characterize each method independently of its change history. Following Chowdhury et al.~\cite{chowdhury2025good}, we extract structural code metrics, including SLOC, cyclomatic complexity (McCabe)~\cite{mccabe1976complexity}, fan-out, and additional metrics such as McClure and unique fan-out. In total, we collect 39 code metrics, all of which are available for both dataset families.

\paragraph{Developer metrics} These capture who has worked on the code or the project. For both families, we record the number of distinct developers who have contributed to the project and the contribution count of the developer responsible for the labeled commit. The \textit{Evolution} family additionally tracks the developer's contribution counts on the method and the total number of contributors to that method. All counts are accumulated from the project's oldest commit up to the labeled commit, ensuring no future activity leaks into the features.

\paragraph{Change-history metrics (Evolution only)} These summarize how the method has changed over its lifetime and represent the process signal that has repeatedly shown to rival or outperform static code metrics for fault prediction~\cite{graves2000predicting, rahman2013how}. We extract 19 metrics, including the edit distance between consecutive versions, raw diff sizes, and the time elapsed since the previous revision. A method at inception has no such history, so these features exist only for the \textit{Evolution} family.

\paragraph{Bug history metrics (Evolution only)} These capture the method's prior bug-fixing activity—14 metrics in total, including the time since its last bug-fix commit and the edit distance of that fix. Like the change-history metrics, they are defined only once a method has accrued a bug-fix history and are restricted to the Evolution family.

\subsubsection{Code Embeddings}
\label{sec:method-embeddings}
Hand-crafted metrics capture code structure but little of its semantics. Prior work shows that learned code representations add predictive signal beyond static metrics~\cite{wang2016automatically, feng2020codebert}, so we also represent each method’s source code as a single dense embedding. Specifically, we encode the concatenation of a method’s documentation comment and its body using \textit{Qwen3-Embedding-8B}~\cite{zhang2025qwen3embedding}, a 4096-dimensional text-embedding model that ranked among the top on the MTEB leaderboard\footnote{\url{https://huggingface.co/spaces/mteb/leaderboard}, last accessed 28/06/2026}. We chose this model for two reasons. First, large language models pretrained on diverse natural language and code corpora learn richer contextual representations of source code than earlier encoder-only models. Second, Qwen3 substantially outperforms CodeBERT~\cite{zhang2025qwen3embedding} on code-related benchmarks, suggesting it captures deeper syntactic and semantic properties of programs.

\subsection{Classification Models}
\label{sec:method-models}
Every model shares a common preprocessing and training pipeline so that differences in reported performance reflect the model itself rather than incidental implementation choices. Tabular features are first standardized using StandardScaler~\cite{pedregosa2011scikit}. We then address class imbalance (buggy methods are the minority class) through a resampling step that is itself an experimental factor. We evaluate four strategies: \textit{i) no resampling}, \textit{ii) SMOTE}~\cite{chawla2002smote}, \textit{iii) random over-sampling (ROS)}, and \textit{iv) random under-sampling (RUS)}~\cite{lemaitre2017imbalanced}. The pipeline ends in one of the classifiers described below.

\subsubsection{Traditional Machine Learning (ML) Models}
\label{sec:method-traditional}
We evaluate five standard ML classifiers spanning linear, tree, ensemble, and neural families: \textit{i) logistic regression (LR)}, as a linear baseline; \textit{ii) decision tree (DT)}, a
single recursively partitioned tree; \textit{iii) random forest (RF)}, an ensemble of decision trees~\cite{breiman2001random}; \textit{iv) XGBoost (XGB)}, a regularized, scalable realization of gradient-boosted trees~\cite{chen2016xgboost}; and \textit{v) multilayer perceptron (MLP)}, a feedforward neural network. When no resampling is applied, each classifier handles class imbalance through its own built-in mechanism: balanced class weights for LR and DT, a balanced bootstrap subsample for RF, a positive-class weight for XGB, and early stopping on the validation split for the MLP~\cite{pedregosa2011scikit, chen2016xgboost}. These models are used as baselines and only trained with tabular features.

\subsubsection{Fusion Models}
\label{sec:method-fusion}
Fusion models combine data from different sources~\cite{gao2020survey}. Following prior work~\cite{mehta2025nested, li2025vdmaf, abdu2024semantic, wang2024just}, we use a two-tower deep learning fusion model instead of flattening the tabular features and code embeddings into a single vector so that each input is processed in its own representation space. One tower projects the high-dimensional code embedding to a compact representation, and the other encodes the tabular features. A fusion head then combines the two outputs to predict \textit{Buggy} or \textit{NotBuggy}.

We explore five fusion strategies for combining the two outputs: \textit{i) Concat}, concatenates the two representations and passes them through an MLP head, the standard late fusion baseline; \textit{ii) Gated}, learns a sigmoid gate that dynamically reweights the two modalities before combining them, allowing the network to suppress whichever is less informative~\cite{arevalo2017gated}; \textit{iii) Attention}, replaces the fixed gate with an attention mechanism that scores and weights each modality~\cite{vaswani2017attention}; \textit{iv) Feature-wise Linear Modulation (FiLM)}, lets the tabular tower modulate the code representation through a learned per-feature scale and shift~\cite{perez2018film}; and \textit{v) Attention\_Gated}, composes the attention and gating mechanisms. All five variants share the same tower architecture, head width, and optimizer, so the only difference between them is the fusion strategy itself.

For class imbalance, the fusion model also uses one of the four resampling strategies similar to the traditional models. When no resampling is used, we instead add a positive-class weight directly into the binary cross-entropy loss~\cite{paszke2019pytorch}, which handles the class imbalance by making the model penalize mistakes on positive samples more heavily. All fusion models are trained with early stopping on the validation split.

\subsection{Evaluation}
\label{sec:method-eval}


\subsubsection{Dataset Splits}
\label{sec:method-splits}

\textit{Project-level split.} We randomly partition all the projects into training, validation, and test sets in a $70/10/20$ ratio. Every method belonging to a given project, therefore, falls in a single split, and no method, or near-duplicate of it, crosses the boundary. We reuse the same project partition across both noise variants and both families for consistent comparisons.

\textit{Version-wise temporal split (Evolution only).} For RQ2, where the task is to predict the bug-proneness of each version as the method evolves, a project-disjoint split ignores time. We therefore construct a temporal split: within each project, we order versions by commit time, train on the oldest $n\%$ of versions, and predict on the remainder, splitting newest versions into validation ($\frac{1}{3}$) and test ($\frac{2}{3}$). We vary $n$ over 30\%, 50\%, and 70\% and produce three variants. This ``train-on-the-past" design is the field standard for time-aware evaluation~\cite{bangash2020time, chowdhury2024method} and avoids the leakage introduced by a random split.

\subsubsection{Evaluation Metrics}
\label{sec:method-metrics}
We report standard metrics for imbalanced classification, treating the minority \textit{Buggy} class as the positive. We report \textit{precision}, \textit{recall}, and \textit{F1}, along with their macro average (\textit{macro-F1}) for both classes. Because accuracy is misleading when one class dominates, we use two imbalance-aware measures. The \textit{Matthews correlation coefficient (MCC)} ranges from +1 for perfect agreement through 0 for random guessing to -1 for total disagreement~\cite{matthews1975comparison}, and is regarded as the most informative metric for imbalanced binary classification~\cite{chicco2020advantages}. The \textit{Area Under the Precision-Recall Curve (PR-AUC)} similarly centers on the minority class, summarizing the precision attainable across recall levels without rewarding correct majority-class predictions. We also report the area under the ROC curve (ROC-AUC) for completeness.

\subsubsection{Statistical Tests}
\label{sec:method-stats}

To decide whether results differ between the Noisy and Less-Noisy dataset variants, we compare their distributions of metric values rather than single values. We test significance with the Wilcoxon rank-sum test~\cite{mcknight2010mann} at $p \le 0.05$ and measure the magnitude of the difference with Cliff's $\delta$~\cite{macbeth2011cliffs}, which we classify as negligible, small, medium, or large following Hess and Kromrey~\cite{hess2004robust}. We report the test result and the effect size together, because a significant difference can still be negligible in practice. When the rank-sum test is inconclusive, we examine the direction of the paired differences with the sign test~\cite{conover1999practical}. It checks whether one variant outperforms the other in more of the paired classifier results, so it can detect a consistent advantage that the rank-sum test may miss. We also compare the variants at the project level with the Wilcoxon signed-rank test~\cite{wilcoxon1992individual}, which tests whether the differences are significant across projects. Because we compare the two variants on many metrics, we control the false discovery rate across all tests with the Benjamini--Hochberg procedure~\cite{benjamini1995controlling}. Finally, to compare two models on the same held-out test set, we use McNemar's test~\cite{mcnemar1947note} on their paired predictions, counting the instances where the two models disagree and testing whether that disagreement is one-sided. We use this test specifically to check whether the fusion model and the metrics-only baseline differ systematically rather than by chance.

\subsubsection{Evaluation Setup}
\label{sec:method-setup}

All experiments were conducted on a High-Performance Computing (HPC) cluster equipped with Intel 8570 CPUs (2.1 GHz) and multiple NVIDIA H100 GPUs. The number of CPUs and GPUs and the memory allocation varied by model, depending on resource availability and scheduling within the cluster. 

\section{Results}
\label{sec:results}

In this section, we present and analyze our findings for the two research questions progressively: first on the Noisy dataset and Less-Noisy dataset using tabular features only, and finally with the fusion models combining metrics and embeddings.

\subsection{RQ1: Predictability at Inception}
\label{sec:res:inception}

Detecting a method's future bug-proneness at its creation, before any change history is available, can help developers prioritize their efforts. Using the \textit{Inception} dataset family, we evaluate this scenario in three stages: a tabular baseline on the \textit{Noisy} variant, the same baseline on the LLM-refined \textit{Less-Noisy} variant, and a fusion model with source-code embeddings. We report MCC and PR-AUC, which remain reliable under the severe class imbalance (2.56\% \textit{Buggy} in the test set), treating \textit{Buggy} as the positive class.

\subsubsection{\textbf{Baseline on the Noisy dataset}}
We first train the tabular classifiers with the four resampling strategies on the \textit{Inception Noisy} variant, the data before untangling. Table~\ref{tab:rq1_1_top_results} reports the top configurations on the validation set. The complete results with all the metrics can be found in our replication package (\texttt{Results/Tables/rq1\_1\_results.pdf}).

\begin{table}[htbp]
\caption{Top performing configurations on the validation set for the \textit{Inception Noisy} dataset.}
\label{tab:rq1_1_top_results}
\setlength{\tabcolsep}{3pt}
\resizebox{\columnwidth}{!}{
    \begin{tabular}{llrrrrr}
    \toprule
    Classifier & Sampler & MCC & AUC\_PR & F1\_Macro & F1\_Buggy & F1\_NotBuggy \\
    \midrule
    MLP & RUS & \textbf{0.18} & \textbf{0.15} & \textbf{0.51} & \textbf{0.18} & 0.83 \\
    RF & RUS & 0.15 & 0.12 & 0.49 & 0.16 & 0.81 \\
    XGB & None & 0.15 & 0.14 & 0.51 & 0.17 &\textbf{0.84} \\
    XGB & ROS & 0.14 & 0.13 & 0.50 & 0.16 & 0.84 \\
    LR & None & 0.14 & 0.11 & 0.49 & 0.16 & 0.82 \\
    \bottomrule
    \end{tabular}
}
\end{table}

We take the strongest configuration, an MLP with RUS, as the baseline, which reaches MCC = 0.18 and PR-AUC = 0.15 on the validation set. On the test set, it falls to MCC = 0.13 and PR-AUC = 0.08. Undersampling achieves high \textit{Buggy} recall (0.71) at the cost of very low precision (0.05), so almost all flagged methods are false positives, and the choice of sampler shifts the metrics only negligibly. Further, a randomized hyperparameter search leaves MCC unchanged and lifts PR-AUC only marginally ($0.08 \rightarrow 0.10$).

These values are modest in absolute terms, but they exceed the performance of a dummy classifier. At 2.56\% prevalence, an all-\textit{NotBuggy} classifier scores MCC~$\approx 0$ and PR-AUC~$\approx 0.026$. The baseline clears both by a wide margin.

\subsubsection{\textbf{Effect of untangling - the Less-Noisy dataset}}
We repeat the identical grid on the \textit{Inception Less-Noisy} variant. Table~\ref{tab:rq1_2_top_results} reports the top configurations, and the full result table is in our replication package (\texttt{Results/Tables/rq1\_2\_results.pdf}).

\begin{table}[htbp]
\caption{Top performing configurations on the validation set for the \textit{Inception Less-Noisy} dataset.}
\label{tab:rq1_2_top_results}
\setlength{\tabcolsep}{3pt}
\resizebox{\columnwidth}{!}{
    \begin{tabular}{llrrrrr}
    \toprule
    Classifier & Sampler & MCC & AUC\_PR & F1\_Macro & F1\_Buggy & F1\_NotBuggy \\
    \midrule
    MLP & RUS & \textbf{0.21} & 0.19 & 0.53 & 0.21 & 0.85 \\
    RF & RUS & 0.20 & 0.16 & 0.52 & 0.20 & 0.84 \\
    XGB & ROS & 0.19 & 0.19 & 0.54 & 0.20 & 0.87 \\
    XGB & RUS & 0.19 & 0.19 & 0.51 & 0.19 & 0.83 \\
    XGB & SMOTE & 0.19 & 0.17 & \textbf{0.59} & \textbf{0.22} & \textbf{0.97} \\
    XGB & None & 0.19 & \textbf{0.20} & 0.54 & 0.20 & 0.87 \\
    \bottomrule
    \end{tabular}
}
\end{table}

No single configuration performs best across all metrics, and the performance differences are modest. To maintain a direct comparison with the \textit{Noisy} baseline, we again select MLP+RUS. On the test set, it achieves an MCC of 0.14 and a PR-AUC of 0.11, improving to 0.16 and 0.15, respectively, after randomized hyperparameter search. Both metrics are substantially higher than those on the \textit{Noisy} dataset.

To assess whether label untangling benefits models broadly rather than a single configuration, we compare all 20 classifier--sampler combinations across the two variants using a Wilcoxon rank-sum test. The \textit{Less-Noisy} variant significantly outperforms the \textit{Noisy} variant on six of ten metrics ($0.003 < p < 0.019$). Cliff's $\delta$ indicates large gains in PR-AUC, ROC-AUC, F1-macro, and Precision-Buggy, and medium gains in MCC and F1-Buggy, while the remaining metrics (all \textit{NotBuggy} related metrics and Buggy recall) show negligible to small effects. Notably, every paired comparison using a sign test favors the \textit{Less-Noisy} variant ($p < 0.001$ for all), indicating that cleaning \textit{Buggy} labels consistently improves minority-class and overall performance.  We also compute per-project test-set MCC for the best model on each dataset variant (MLP + RUS in both cases) and compare them with a paired  Wilcoxon signed-rank test. Less-Noisy differs significantly from Noisy ($p \approx 0.004$) and has higher MCC in 15 of 20 projects, showing that the effect of untangling also holds at the project level.

\subsubsection{\textbf{Adding code semantics - the fusion model}}
Finally, we add the source-code embedding with tabular features and train the two-tower fusion classifiers on the Less-Noisy variant. Table~\ref{tab:rq1_3_top_results} reports the top configurations, and the full table is in our replication package (\texttt{Results/Tables/rq1\_3\_results.pdf}).

\begin{table}[htbp]
\caption{Top performing configurations on the validation set of \textit{Inception Less-Noisy} dataset using Fusion models.}
\label{tab:rq1_3_top_results}
\setlength{\tabcolsep}{3pt}
\resizebox{\columnwidth}{!}{
    \begin{tabular}{llrrrrr}
    \toprule
    Fusion & Sampler & MCC & AUC\_PR & F1\_Macro & F1\_Buggy & F1\_NotBuggy \\
    \midrule
    Concat & None & \textbf{0.26} & \textbf{0.21} & \textbf{0.63} & \textbf{0.29} & 0.96 \\
    Gated & None & 0.24 & 0.19 & 0.62 & 0.27 & 0.96 \\
    Attention & None & 0.23 & 0.20 & 0.61 & 0.26 & \textbf{0.97} \\
    Concat & RUS & 0.21 & 0.20 & 0.55 & 0.21 & 0.88 \\
    Attention\_Gated & RUS & 0.21 & 0.21 & 0.53 & 0.21 & 0.86 \\
    \bottomrule
    \end{tabular}
}
\end{table}

A plain concatenation fusion is best on validation, reaching MCC~$=0.26$, PR-AUC$=0.21$, F1-macro~$=0.63$, and F1-Buggy~$=0.29$. A McNemar test on the test-set predictions confirms that this fusion model and the tuned metrics-only \textit{Less-Noisy} baseline disagree systematically, with the disagreement strongly favoring the fusion model (49{,}353 vs.\ 4{,}182 discordant predictions, $p \approx 0$).

\begin{figure}[h]
    \centering
    \includegraphics[width=0.82\linewidth]{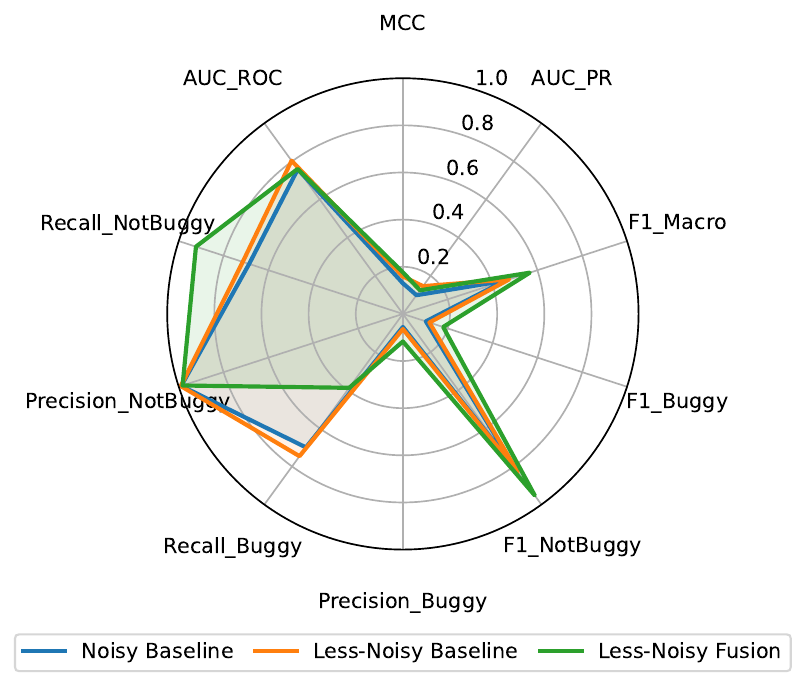}
    \caption{Test-set metrics of the baselines and best fusion model on the \textit{Inception} dataset. Results improve gradually, and fusion leads on most metrics.}
    \label{fig:rq1_comparison}
\end{figure}

On the test set, the fusion model’s performance falls below its validation level. Even so, it achieves the highest MCC of the three cases (0.18, vs.\ 0.16 for tabular \textit{Less-Noisy} and 0.13 for tabular \textit{Noisy}) and the highest F1-Buggy (0.18, vs.\ 0.12 and 0.10). Its PR-AUC (0.12) and ROC-AUC (0.76), however, fall below those of the tabular \textit{Less-Noisy} baseline (0.15 and 0.80). Fig.~\ref{fig:rq1_comparison} summarizes the three cases across metrics.

We also applied the fusion techniques to the \textit{Inception Noisy} dataset. The best configuration on validation data, \textit{Gated} fusion without sampling, reaches 0.20 MCC and 0.16 AUC\_PR. This is 0.02 MCC above tabular \textit{Noisy}, but 0.01 and 0.06 below tabular and fusion \textit{Less-Noisy}, respectively. Untangling therefore helps more than fusion, and combining them yields the highest MCC.

\begin{figure}[h]
    \centering
    \includegraphics[width=1\linewidth]{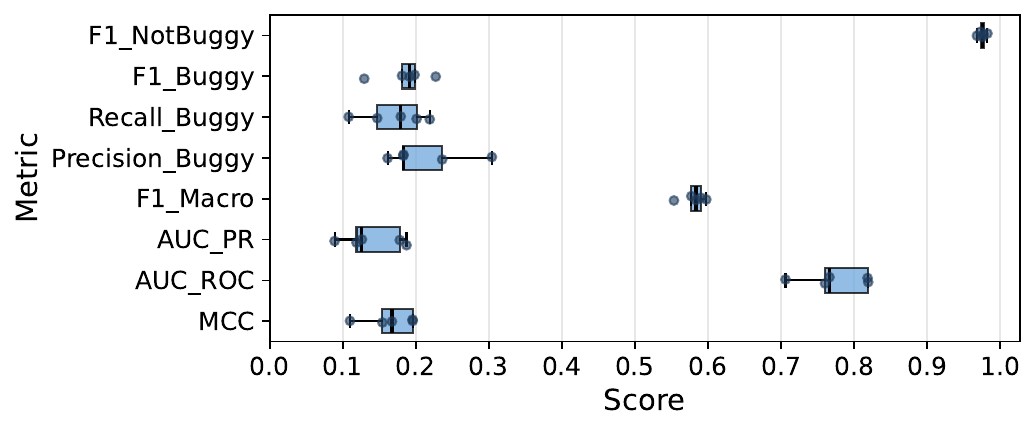}
    \caption{Five-fold cross-validation of the best fusion model on the full \textit{Inception} Less-Noisy dataset ($\approx20$ projects per fold). The wide fold-to-fold spread shows that project composition, not model quality, drives much of the variation in reported performance.}
    \label{fig:rq1_3_fusion_cv}
\end{figure}

\textbf{Why does validation-to-test drop?}
Across all experiments, performance drops consistently on the test set. Since the test set contains twice as many projects as the validation set (20 vs. 10) and has a lower \textit{Buggy} prevalence (2.56\% vs.\ 4.73\%), we hypothesized that this gap is caused by differences in project composition rather than model quality. To investigate, we performed 5-fold project-level cross-validation over the full dataset, with each fold holding approximately 20 projects (Fig.~\ref{fig:rq1_3_fusion_cv}). Each project appears in only one split per fold, preventing data leakage. The results show substantial variation across folds, with MCC ranging from 0.11 to 0.20 and similar variability in the other metrics, indicating that the choice of test projects has a strong influence on the reported performance.

\begin{figure}
    \centering
    \includegraphics[width=0.9\columnwidth]{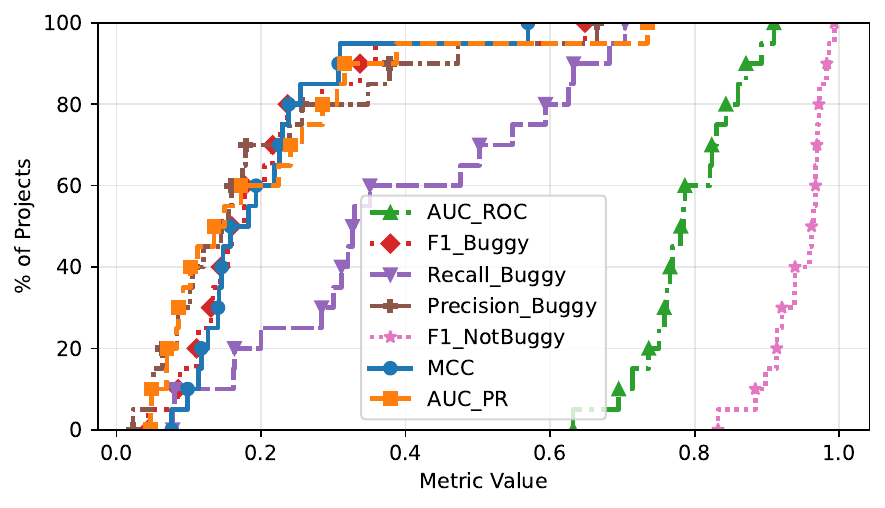}
    \caption{CDF of per-project metrics for the best fusion model on the 20 test projects. All projects outperform trivial baselines (MCC~$>0$, ROC-AUC~$>0.5$, PR-AUC above the \textit{Buggy} rate), but performance varies widely. For readability, the number of markers is fewer than the number of data points.}
    \label{fig:fusion_best_cdf_projectwise}
\end{figure}

\textbf{Per-project behavior.}
We then evaluate the best fusion model separately on each of the 20 test projects (Fig.~\ref{fig:fusion_best_cdf_projectwise}). The result is encouraging in one respect and sobering in another.
All 20 projects perform above chance: each has MCC~$>0$ and ROC-AUC~$>0.5$, and its PR-AUC exceeds its \textit{Buggy} prevalence. The median per-project MCC (0.17) is close to the overall value (0.18), but performance varies substantially. MCC ranges from 0.57 for \textit{nacos}, which also has the highest \textit{Buggy} prevalence ($\approx19\%$), to 0.08--0.12 for the four most imbalanced projects (\textit{mybatis-plus}, \textit{hadoop}, \textit{guava}, and \textit{spring-framework}, each with $\approx0.5$--1.2\% \textit{Buggy} methods). These low performers include both the smallest project (\textit{mybatis-plus}, 771 methods) and the largest (\textit{hadoop}, 60.7k methods), suggesting that class imbalance matters more than project size. However, the relationship is not strictly monotonic. For example, \textit{xerces2-j} has a relatively high \textit{Buggy} prevalence (15.5\%) but achieves an MCC of only 0.14.

\begin{summarybox}
\textbf{RQ1 Summary:} Untangling consistently improves inception-time prediction, and fusing code embeddings raises MCC and F1-Buggy further at a small cost in PR-AUC and ROC-AUC. Severe class imbalance and variation across projects remain the main limitations, leaving inception-time bug prediction far from solved.
\end{summarybox}

\subsection{RQ2: Predictability Through Evolution}
\label{sec:res:evolution}

Methods evolve over time. A method's body and sometimes its entire logic, can change many times after inception. Also a method can become clean or stay buggy even after a bug fix. Detecting bug-proneness at each stage of a method's evolution is therefore the more operational question.  Using the \textit{Evolution} dataset family, we evaluate this scenario in three stages (a tabular baseline on the \textit{Noisy} variant, the same baseline on the LLM-untangled \textit{Less-Noisy} variant, and a fusion model adding code embeddings) and again foreground MCC and PR-AUC, taking \textit{Buggy} as the positive class. The imbalance here is even more severe than at inception: the test set is only 0.94\% \textit{Buggy}.

\subsubsection{\textbf{Baseline on the Noisy dataset}}

We train the tabular classifiers with the four resampling strategies on the \textit{Evolution Noisy} variant, as in RQ1. Table~\ref{tab:rq2_1_top_results}  reports the top configurations and the full result table is in our replication package (\texttt{Results/Tables/rq2\_1\_results.pdf}).

\begin{table}[htbp]
\caption{Top performing configurations on the validation set for the \textit{Evolution Noisy} dataset.}
\label{tab:rq2_1_top_results}
\setlength{\tabcolsep}{3pt}
\resizebox{\columnwidth}{!}{
\begin{tabular}{llrrrrr}
\toprule
Classifier & Sampler & MCC & AUC\_PR & F1\_Macro & F1\_Buggy & F1\_NotBuggy \\
\midrule
MLP & None & \textbf{0.18} & \textbf{0.12} & \textbf{0.57} & 0.15 & \textbf{0.99} \\
XGB & SMOTE & 0.15 & 0.06 & 0.57 & \textbf{0.16} & 0.98 \\
RF & ROS & 0.15 & 0.11 & 0.54 & 0.09 & 0.99 \\
RF & None & 0.14 & 0.11 & 0.52 & 0.06 & 0.99 \\
DT & ROS & 0.12 & 0.03 & 0.55 & 0.13 & 0.97 \\
\bottomrule
\end{tabular}
}
\end{table}

The strongest is an MLP without resampling, reaching MCC~$=0.18$ and PR-AUC~$=0.12$ on validation and falling to MCC~$=0.12$ and PR-AUC~$=0.05$ on the test set. A randomized hyperparameter search helps here, lifting the scores to MCC~$=0.14$ and PR-AUC~$=0.09$. These numbers are weak, but again non-trivial. At 0.94\% prevalence, an all-\textit{NotBuggy} classifier scores MCC~$\approx 0$ and PR-AUC~$\approx 0.009$; the tuned baseline clears both. Version-level tabular features thus carry a real but faint signal, like inception-time ones.

\subsubsection{\textbf{Effect of untangling: the Less-Noisy dataset}}
We repeat the same experiments on the \textit{Evolution Less-Noisy} dataset. Table~\ref{tab:rq2_2_top_results} presents the top configurations and the full result table is in our replication package (\texttt{Results/Tables/rq2\_2\_results.pdf}).

\begin{table}[htbp]
\caption{Top performing configurations on the validation set for the \textit{Evolution Less-Noisy} dataset.}
\label{tab:rq2_2_top_results}
\setlength{\tabcolsep}{3pt}
\resizebox{\columnwidth}{!}{
\begin{tabular}{llrrrrr}
\toprule
Classifier & Sampler & MCC & AUC\_PR & F1\_Macro & F1\_Buggy & F1\_NotBuggy \\
\midrule
MLP & None & \textbf{0.23} & \textbf{0.15} & \textbf{0.58} & \textbf{0.17} & \textbf{0.99} \\
RF & ROS & 0.17 & 0.14 & 0.55 & 0.10 & 0.99 \\
RF & None & 0.16 & 0.13 & 0.53 & 0.07 & 0.99 \\
XGB & SMOTE & 0.15 & 0.08 & 0.57 & 0.16 & 0.98 \\
XGB & None & 0.14 & 0.13 & 0.50 & 0.10 & 0.90 \\
\bottomrule
\end{tabular}
}
\end{table}

The MLP without resampling leads on most metrics, reaching MCC = 0.23 and PR-AUC = 0.15 on validation (+0.05 and +0.03 over the Noisy baseline) before dropping to MCC = 0.15 and PR-AUC = 0.09 on the test set. Here, in contrast to the Noisy variant, tuning does not improve the result.

To test whether untangling helps in general, we compare the two variants' configurations (5 classifiers $\times$ 4 samplers) per metric with a Wilcoxon rank-sum test, as in RQ1. The result is weaker than at inception. Only ROC-AUC clears significance ($p \approx 0.02$), and it does so with a large effect. The direction, however, is consistent. The Less-Noisy variant is higher in 15 to 18 of the 20 paired comparisons for these metrics, and the sign test is significant for them ($0.0006 < p < 0.02$). Untangling therefore provides a consistent, if modest, benefit for version-level bug prediction.  We also run the project-level Wilcoxon signed-rank test on the MCC of MLP (no resampling) trained on the Noisy and Less-Noisy variants. The difference here also is not significant for MCC ($p \approx 0.48$), and Less-Noisy has higher MCC in only 12 of 20 projects. Its ROC-AUC, however, is significantly higher (16 of 20 projects, $p \approx 0.001$). Untangling thus improves results consistently overall, but at the project level the gain shows in ROC-AUC.

\subsubsection{\textbf{Adding code semantics: the fusion model}}

Finally, we add the code embedding and train the two-tower fusion classifiers on the Less-Noisy variant. Table~\ref{tab:rq2_3_top_results} reports the top configurations and the full result table is in our replication package (\texttt{Results/Tables/rq2\_3\_results.pdf}). 

\begin{table}[htbp]
\caption{Top performing configurations on the validation set of \textit{Evolution Less-Noisy} dataset using Fusion models.}
\label{tab:rq2_3_top_results}
\setlength{\tabcolsep}{3pt}
\resizebox{\columnwidth}{!}{
\begin{tabular}{llrrrrr}
\toprule
Fusion & Sampler & MCC & AUC\_PR & F1\_Macro & F1\_Buggy & F1\_NotBuggy \\
\midrule
Gated & None & \textbf{0.24} & \textbf{0.17} & \textbf{0.62} & \textbf{0.24} & \textbf{0.99} \\
Concat & None & 0.20 & 0.15 & 0.60 & 0.21 & 0.99 \\
Attention\_Gated & None & 0.19 & 0.15 & 0.59 & 0.20 & 0.99 \\
Attention & None & 0.18 & 0.14 & 0.58 & 0.18 & 0.99 \\
Attention\_Gated & ROS & 0.18 & 0.15 & 0.57 & 0.17 & 0.97 \\
\bottomrule
\end{tabular}
}
\end{table}

\begin{figure}[h]
    \centering
    \includegraphics[width=0.81\linewidth]{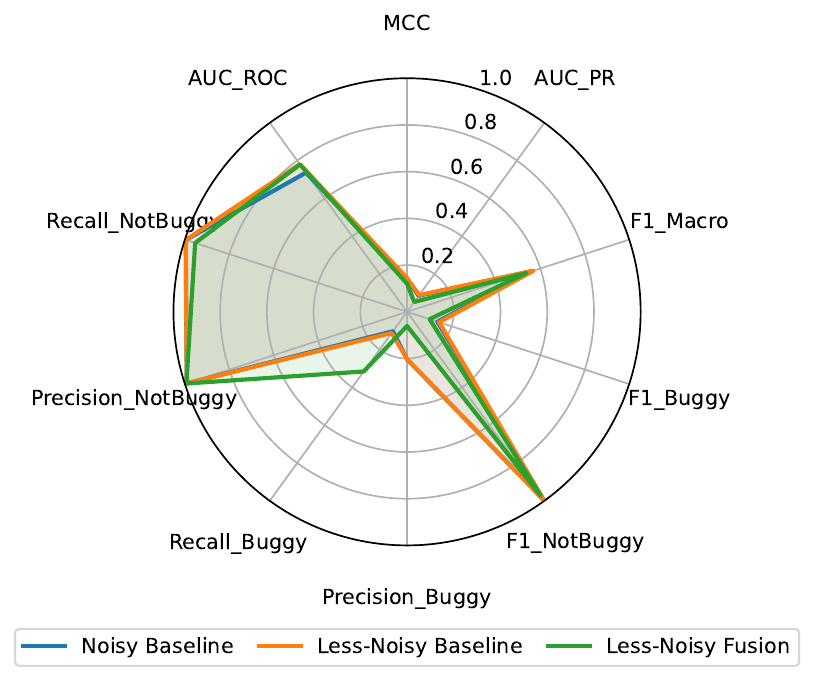}
    \caption{Test-set metrics for baselines and the
    best fusion model on the Evolution family. Fusion and the tabular Less-Noisy baseline have similar results overall, with fusion providing higher buggy recall.}
    \label{fig:rq2_comparison}
\end{figure}

A gated fusion is best on validation, leading on most metrics with MCC~$=0.24$ and PR-AUC~$=0.17$. On the test set, however, the result falls again dramatically to MCC~$=0.12$ and PR-AUC~$=0.05$, below the tuned tabular baselines. Fig.~\ref{fig:rq2_comparison} summarizes the three cases across metrics.

We also use the \textit{Evolution Noisy} dataset with these fusion techniques, and surprisingly we get slightly worse result ($-0.007$ MCC) than the tabular \textit{Noisy} baseline and as well as from \textit{Less-Noisy} experiments. In this dataset, untangling helps but embeddings do not.

\begin{figure}
    \centering
    \includegraphics[width=.95\linewidth]{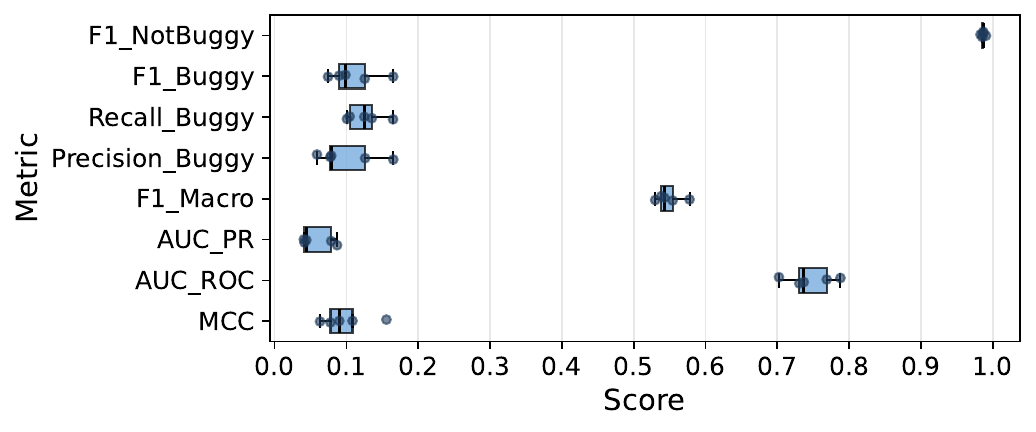}
    \caption{Five-fold cross-validation of the best fusion model over the full
    Evolution Less-Noisy dataset ($\approx20$ projects per fold). The wide
    fold-to-fold spread shows that project composition, not model quality, drives
    much of the variation in reported performance.}
    \label{fig:rq2_3_fusion_cv}
\end{figure}

\textbf{Why the validation-to-test drop?}
To investigate the large drop in test performance, we perform the same analysis as in RQ1. The results show that test performance again depends strongly on the projects included in the test split (Fig.~\ref{fig:rq2_3_fusion_cv}).

The 5-fold project-level cross-validation shows that across folds, the MCC is low and variable (median~$\approx$~0.09, range 0.06 to 0.16) and other metrics also show the same trend. The fold-to-fold variance is large relative to the mean, confirming that project composition drives much of the headline number.

\begin{figure}
    \centering
    \includegraphics[width=0.89\columnwidth]{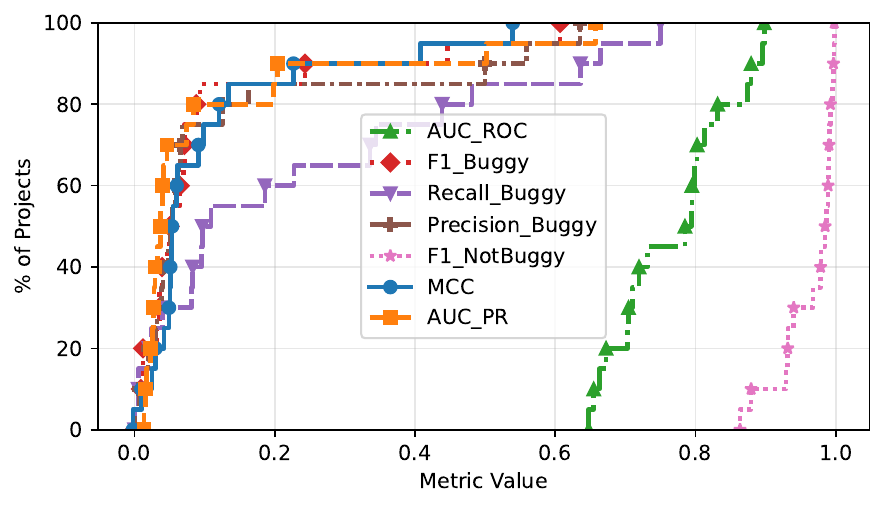}
    \caption{CDF of per-project metrics for the best fusion model on the 20 Evolution
    test projects. Nineteen of twenty clear MCC~$>0$, but the median per-project MCC
    is only 0.05. For readability the number of markers is fewer than the number of
    data points.}
    \label{fig:rq2_fusion_best_cdf_projectwise}
\end{figure}

\textbf{Per-project behavior.}
Evaluating the best fusion model separately on each of the 20 test projects (Fig.~\ref{fig:rq2_fusion_best_cdf_projectwise}) reveals the same pattern as RQ1, although with lower performance. Nearly every project outperforms its trivial baseline: 19 of 20 projects achieve MCC~$>0$ (the exception is \textit{dropwizard}, with MCC = -0.002), all achieve ROC-AUC~$>0.5$, and every project's PR-AUC exceeds its \textit{Buggy} prevalence. Despite this, project-level performance remains low and varies widely. The median MCC is only 0.05, ranging from 0.54 for \textit{nacos} and 0.41 for \textit{xerces2-j}, both with approximately 14\% \textit{Buggy} methods, to nearly zero for projects with the lowest \textit{Buggy} prevalence. As in RQ1, these results suggest that prediction performance is driven by class imbalance.

\textbf{Version-wise temporal split.}
All the results use the project-disjoint split, which imposes a cross-project cold start. The Evolution family admits the ``train-on-past, predict-future'' protocol using the version-wise temporal split. We experimented on selected best models with this temporal split dataset, MLP for both tabular \textit{Noisy} and \textit{Less-Noisy} dataset and gated fusion for tabular + code embeddings. Table~\ref{tab:rq2_3_comparison_v_split} shows the performance at different split fractions.

\begin{table}[htbp]
\caption{Scores on the test set for different temporal splits. Train\% is the earliest share of the data used for training; Buggy\% is the share of all buggy samples that fall in that training portion.}
\label{tab:rq2_3_comparison_v_split}
\setlength{\tabcolsep}{3pt}
\resizebox{\columnwidth}{!}{
\begin{tabular}{llcrrrrr}
\toprule
Setting & Train\% & Buggy\% & MCC & AUC\_PR & F1\_Macro & F1\_Buggy & F1\_NotBuggy \\
\midrule
\multirow{3}{*}{\makecell[l]{Noisy\\MLP}}
 & 70 & 68.12 & 0.128 & 0.088 & 0.537 & 0.087 & 0.988 \\
 & 50 & 54.77 & \textbf{0.157} & \textbf{0.106} & \textbf{0.557} & \textbf{0.124} & 0.989 \\
 & 30 & 38.68 & 0.145 & 0.074 & 0.543 & 0.096 & \textbf{0.990} \\
\midrule
\multirow{3}{*}{\makecell[l]{Less-Noisy\\MLP}}
 & 70 & 63.17 & 0.177 & \textbf{0.123} & 0.543 & 0.093 & 0.992 \\
 & 50 & 51.07 & \textbf{0.179} & 0.106 & \textbf{0.559} & \textbf{0.124} & \textbf{0.994} \\
 & 30 & 34.82 & 0.164 & 0.086 & 0.550 & 0.106 & \textbf{0.994} \\
\midrule
\multirow{3}{*}{\makecell[l]{Less-Noisy\\Gated fusion}}
 & 70 & 63.17 & 0.217 & 0.181 & 0.608 & 0.230 & 0.987 \\
 & 50 & 51.07 & \textbf{0.224} & \textbf{0.182} & \textbf{0.612} & \textbf{0.232} & 0.991 \\
 & 30 & 34.82 & 0.200 & 0.143 & 0.598 & 0.204 & \textbf{0.992} \\
\bottomrule
\end{tabular}
}
\end{table}

We observe that better performance is achieved in the untangled \textit{Less-Noisy} dataset than the \textit{Noisy} dataset and result further improves using the fusion technique. These results are also better than those obtained with the project-disjoint split. For instance, the fusion model achieves MCC values of 0.200, 0.224, and 0.217 when trained on 30\%, 50\%, and 70\% of the data, respectively, compared with an MCC of 0.12 for the project-disjoint split. However, the two evaluation protocols are not directly comparable. The temporal split allows earlier versions of the same method to inform predictions for later versions, whereas the project-disjoint split requires generalization to entirely unseen projects. The large performance gap therefore suggests that differences between projects are the primary challenge to model generalization.

\begin{summarybox}
\textbf{RQ2 Summary:} Untangling gives a small but consistent gain in version-level prediction, while code embeddings do not. Performance remains limited by class imbalance, while the temporal-split results suggest that project-specific models are more effective than cross-project models. Overall, version-level prediction remains far from deployment-ready.
\end{summarybox}
\section{Discussion}
\label{sec:discussion}

Across both RQs, the results tell one story: method-level bug prediction remains challenging even after addressing the field's known obstacles. Untangling improves prediction, and fused code embeddings add further lift in some cases. Yet neither generalizes across projects, and per-project accuracy varies widely with each project's bug rate. Here, we draw four implications from these findings and discuss future work.

\subsection{Implications}
\textit{Cleaning labels is worth the effort.} Removing tangled noise with an LLM improved Buggy-class and aggregate metrics across both dataset families. We can be fairly confident that this gain comes from label quality rather than a shift in class balance, because the Noisy and Less-Noisy variants are matched in class counts. This suggests LLM-based untangling~\cite{opu2025llm} is a practical way to clean datasets at scale, and cleaner labels yield measurably better predictors.


\textit{Class imbalance, not project size, is the dominant limit.} Per-project performance is driven more by the prevalence of buggy methods than by project size. Models consistently perform better on projects with a higher proportion of buggy methods, while performance degrades on highly imbalanced projects regardless of the number of methods. This pattern holds across both inception and evolution, suggesting that extreme class imbalance—not project scale—is the primary obstacle to accurate prediction. Our results further indicate that handling imbalance within the learning algorithm can be as effective as, or more effective than, resampling techniques, highlighting imbalance-aware learning as a promising direction.

\textit{Project composition drives the headline number.} Five-fold cross-validation over the full datasets exposes a wide fold-to-fold spread, and our validation and test splits differ in Buggy prevalence ($4.73\%$ vs.\ $2.56\%$ at inception). Much of the variation in any single reported score is therefore an artifact of which projects land in the test split. In other words, one train-test split is not enough to judge a model; researchers should report results across several folds and for individual projects.

\textit{Within-project signal beats cross-project.} Model performance is substantially higher under the temporal split than under the project-disjoint split, highlighting the difficulty of cross-project generalization. Unlike the project-disjoint setting, the temporal setting benefits from historical information about the same methods, allowing models to exploit project-specific patterns that are unavailable in a cold-start scenario. This observation is consistent with prior work showing that time-aware evaluation is more realistic and generally more favorable than cross-project prediction~\cite{bangash2020time, chowdhury2024method}.

\subsection{Future Work}
\label{sec:future-work}
Our results point to two main gaps: severe class imbalance and limited cross-project generalization. One direction is imbalance-aware learning, including cost-sensitive learning and bug augmentation using generative models to synthesize realistic buggy methods. These approaches could better represent the minority class and make models more robust. Another direction is project-specific adaptation, where a model is pre-trained on many projects and then fine-tuned using the target project to better capture project-specific characteristics. Finally, LLMs offer a promising alternative to conventional methods. By reasoning over both source code and its evolution, LLMs may better capture semantic and temporal information, leading to more accurate method-level bug prediction. 

\subsection{Threats to Validity}
\label{sec:threats}

\textbf{Construct validity} is threatened by our keyword-based labeling, which may occasionally assign wrong labels. We also label a method \textit{NotBuggy} if we observe no bug-fixing commit for it within five years, extending the two-year window of~\cite{chowdhury2024method}; such methods may still contain latent bugs that are fixed only after our observation window ends. \textbf{Internal validity} is threatened by our choice of untangling LLM and of statistical tests. Our statistical tests are also widely adopted in software engineering research~\cite{bangash2020time, chowdhury2018exploratory, chowdhury2019greenscaler}. \textbf{External validity} is limited because we studied only open-source Java projects, so our findings may not generalize to closed-source software or other languages, where development practices and bug-fixing conventions may differ. We partly mitigate this by using 100 projects of varying size and domain. \textbf{Conclusion validity} may be affected by any of the above-mentioned threats.




\section{Conclusion}
\label{sec:conclusion}
We present a large-scale method-level bug prediction study that tackles three obstacles in a single pipeline: inaccurate labels, unrealistic evaluation, and shallow features. We reduce label noise with LLM-based untangling, study two prediction settings for realistic evaluation, and combine code embeddings with tabular features. Our results show that untangling yields consistent improvements, whereas code embeddings do not. Overall, MLBP remains far from solved, largely because of class imbalance and poor cross-project generalization. Establishing this ceiling under a rigorous, realistic, and embedding-augmented pipeline is important, as it suggests that cleaner labels or richer features alone are unlikely to close the remaining gap, pointing toward imbalance-aware learning and per-project adaptation as a direction for future work.

\section*{Acknowledgment}
ChatGPT was used to check spelling and grammar, refine word choice, and improve presentation. This research was partially supported by an NSERC Discovery grant.






\bibliographystyle{IEEEtran}
\bibliography{references}

@incollection{wilcoxon1992individual,
  title={Individual comparisons by ranking methods},
  author={Wilcoxon, Frank},
  booktitle={Breakthroughs in statistics: Methodology and distribution},
  pages={196--202},
  year={1992},
  publisher={Springer}
}

@article{gao2020survey,
	title        = {A survey on deep learning for multimodal data fusion},
	author       = {Gao, Jing and Li, Peng and Chen, Zhikui and Zhang, Jianing},
	year         = 2020,
	journal      = {Neural computation},
	publisher    = {MIT Press One Rogers Street, Cambridge, MA 02142-1209, USA journals-info~…},
	volume       = 32,
	number       = 5,
	pages        = {829--864}
}

@article{mehta2025nested,
	title        = {Nested deep learning with learned network embeddings for software defect prediction},
	author       = {Mehta, Sweta and Kumar, Lov and Misra, Sanjay and Patnaik, K Sridhar and Singh, Vikram},
	year         = 2025,
	journal      = {Applied Soft Computing},
	publisher    = {Elsevier},
	volume       = 174,
	pages        = 113057
}

@article{li2025vdmaf,
	title        = {VDMAF: Cross-language source code vulnerability detection using multi-head attention fusion},
	author       = {Li, Yang and Luo, Qin and Wu, Peng and Zheng, Hongdi},
	year         = 2025,
	journal      = {Information and Software Technology},
	publisher    = {Elsevier},
	volume       = 183,
	pages        = 107739
}

@article{abdu2024semantic,
	title        = {Semantic and traditional feature fusion for software defect prediction using hybrid deep learning model},
	author       = {Abdu, Ahmed and Zhai, Zhengjun and Abdo, Hakim A and Algabri, Redhwan and Al-Masni, Mohammed A and Muhammad, Mannan Saeed and Gu, Yeong Hyeon},
	year         = 2024,
	journal      = {Scientific Reports},
	publisher    = {Nature Publishing Group UK London},
	volume       = 14,
	number       = 1,
	pages        = 14771
}

@article{wang2024just,
	title        = {Just-in-time todo-missed commits detection},
	author       = {Wang, Haoye and Gao, Zhipeng and Hu, Xing and Lo, David and Grundy, John and Wang, Xinyu},
	year         = 2024,
	journal      = {IEEE Transactions on Software Engineering},
	publisher    = {IEEE},
	volume       = 50,
	number       = 11,
	pages        = {2732--2752}
}

@article{chowdhury2024method,
	title        = {{Method-level Bug Prediction: Problems and Promises}},
	author       = {Shaiful Chowdhury and Gias Uddin and Hadi Hemmati and Reid Holmes},
	year         = 2024,
	journal      = {ACM TOSEM, 33(4), Article 98},
	doi          = {10.1145/3640331}
}

@inproceedings{giger2012method,
	title        = {{Method-level Bug Prediction}},
	author       = {Emanuel Giger and Marco D'Ambros and Martin Pinzger and Harald C. Gall},
	year         = 2012,
	booktitle    = {ESEM 2012, pp. 171-180},
	doi          = {10.1145/2372251.2372285}
}

@inproceedings{hata2012bug,
	title        = {{Bug Prediction Based on Fine-Grained Module Histories}},
	author       = {Hideaki Hata and Osamu Mizuno and Tohru Kikuno},
	year         = 2012,
	booktitle    = {ICSE 2012, pp. 200-210},
	doi          = {10.1109/ICSE.2012.6227193}
}

@inproceedings{pascarella2018reevaluating,
	title        = {{Re-evaluating Method-Level Bug Prediction}},
	author       = {Luca Pascarella and Fabio Palomba and Alberto Bacchelli},
	year         = 2018,
	booktitle    = {SANER 2018, pp. 592-601},
	doi          = {10.1109/SANER.2018.8330264}
}

@article{pascarella2020negative,
	title        = {{On the performance of method-level bug prediction: A negative result}},
	author       = {Luca Pascarella and Fabio Palomba and Alberto Bacchelli},
	year         = 2020,
	journal      = {Journal of Systems and Software, 161, 110493},
	doi          = {10.1016/j.jss.2019.110493}
}

@article{kamei2013largescale,
	title        = {{A Large-Scale Empirical Study of Just-in-Time Quality Assurance}},
	author       = {Yasutaka Kamei and Emad Shihab and Bram Adams and Ahmed E. Hassan and Audris Mockus and Anand Sinha and Naoyasu Ubayashi},
	year         = 2013,
	journal      = {IEEE TSE, 39(6), pp. 757-773},
	doi          = {10.1109/TSE.2012.70}
}

@article{pascarella2019finegrained,
	title        = {{Fine-grained just-in-time defect prediction}},
	author       = {Luca Pascarella and Fabio Palomba and Alberto Bacchelli},
	year         = 2019,
	journal      = {Journal of Systems and Software, 150, pp. 22-36},
	doi          = {10.1016/j.jss.2018.12.001}
}

@inproceedings{pornprasit2021jitline,
	title        = {{JITLine: A Simpler, Better, Faster, Finer-grained Just-In-Time Defect Prediction}},
	author       = {Chanathip Pornprasit and Chakkrit Tantithamthavorn},
	year         = 2021,
	booktitle    = {MSR 2021, pp. 369-379},
	doi          = {10.1109/MSR52588.2021.00049}
}

@article{sliwerski2005when,
	title        = {{When do changes induce fixes?}},
	author       = {Jacek Sliwerski and Thomas Zimmermann and Andreas Zeller},
	year         = 2005,
	journal      = {MSR 2005 / ACM SIGSOFT Software Engineering Notes 30(4), pp. 1-5},
	doi          = {10.1145/1083142.1083147}
}

@article{dacosta2017framework,
	title        = {{A Framework for Evaluating the Results of the SZZ Approach for Identifying Bug-Introducing Changes}},
	author       = {Daniel Alencar da Costa and Shane McIntosh and Weiyi Shang and Uira Kulesza and Roberta Coelho and Ahmed E. Hassan},
	year         = 2017,
	journal      = {IEEE Transactions on Software Engineering, 43(7), pp. 641-657},
	doi          = {10.1109/TSE.2016.2616306}
}

@inproceedings{ray2016naturalness,
	title        = {{On the ''Naturalness'' of Buggy Code}},
	author       = {Baishakhi Ray and Vincent Hellendoorn and Saheel Godhane and Zhaopeng Tu and Alberto Bacchelli and Premkumar Devanbu},
	year         = 2016,
	booktitle    = {ICSE 2016, pp. 428-439},
	doi          = {10.1145/2884781.2884848}
}

@inproceedings{herzig2013impact,
	title        = {{The impact of tangled code changes}},
	author       = {Kim Herzig and Andreas Zeller},
	year         = 2013,
	booktitle    = {MSR 2013, pp. 121-130},
	doi          = {10.1109/MSR.2013.6624018}
}

@article{herzig2016impact,
	title        = {{The impact of tangled code changes on defect prediction models}},
	author       = {Kim Herzig and Sascha Just and Andreas Zeller},
	year         = 2016,
	journal      = {Empirical Software Engineering, 21(2), pp. 303-336},
	doi          = {10.1007/s10664-015-9376-6}
}

@inproceedings{dias2015untangling,
	title        = {{Untangling fine-grained code changes}},
	author       = {Martin Dias and Alberto Bacchelli and Georgios Gousios and Damien Cassou and Stephane Ducasse},
	year         = 2015,
	booktitle    = {SANER 2015, pp. 341-350},
	doi          = {10.1109/SANER.2015.7081844}
}

@inproceedings{partachi2020flexeme,
	title        = {{Flexeme: Untangling Commits Using Lexical Flows}},
	author       = {Profir-Petru Partachi and Santanu Kumar Dash and Miltiadis Allamanis and Earl T. Barr},
	year         = 2020,
	booktitle    = {ESEC/FSE 2020, pp. 63-74},
	doi          = {10.1145/3368089.3409693}
}

@inproceedings{opu2025llm,
	title        = {{LLM-Based Detection of Tangled Code Changes for Higher-Quality Method-Level Bug Datasets}},
	author       = {Md Nahidul Islam Opu and Shaowei Wang and Shaiful Chowdhury},
	year         = 2026,
	booktitle    = {Mining Software Repositories}
}

@inproceedings{jimenez2019importance,
	title        = {{The Importance of Accounting for Real-World Labelling When Predicting Software Vulnerabilities}},
	author       = {Matthieu Jimenez and Renaud Rwemalika and Mike Papadakis and Federica Sarro and Yves Le Traon and Mark Harman},
	year         = 2019,
	booktitle    = {ESEC/FSE 2019, pp. 695-705},
	doi          = {10.1145/3338906.3338941}
}

@inproceedings{rahman2013how,
	title        = {{How, and why, process metrics are better}},
	author       = {Foyzur Rahman and Premkumar Devanbu},
	year         = 2013,
	booktitle    = {ICSE 2013, pp. 432-441},
	doi          = {10.1109/ICSE.2013.6606589}
}

@inproceedings{bird2011dont,
	title        = {{Don't Touch My Code! Examining the Effects of Ownership on Software Quality}},
	author       = {Christian Bird and Nachiappan Nagappan and Brendan Murphy and Harald Gall and Premkumar Devanbu},
	year         = 2011,
	booktitle    = {ESEC/FSE 2011, pp. 4-14},
	doi          = {10.1145/2025113.2025119}
}

@inproceedings{wang2016automatically,
	title        = {{Automatically Learning Semantic Features for Defect Prediction}},
	author       = {Song Wang and Taiyue Liu and Lin Tan},
	year         = 2016,
	booktitle    = {ICSE 2016, pp. 297-308},
	doi          = {10.1145/2884781.2884804}
}

@inproceedings{feng2020codebert,
	title        = {{CodeBERT: A Pre-Trained Model for Programming and Natural Languages}},
	author       = {Zhangyin Feng and Daya Guo and Duyu Tang and Nan Duan and Xiaocheng Feng and Ming Gong and Linjun Shou and Bing Qin and Ting Liu and Daxin Jiang and Ming Zhou},
	year         = 2020,
	booktitle    = {Findings of EMNLP 2020, pp. 1536-1547},
	doi          = {10.18653/v1/2020.findings-emnlp.139}
}

@article{hall2012systematic,
	title        = {{A Systematic Literature Review on Fault Prediction Performance in Software Engineering}},
	author       = {Tracy Hall and Sarah Beecham and David Bowes and David Gray and Steve Counsell},
	year         = 2012,
	journal      = {IEEE Transactions on Software Engineering, 38(6), pp. 1276-1304},
	doi          = {10.1109/TSE.2011.103}
}

@article{bangash2020time,
	title        = {{On the time-based conclusion stability of cross-project defect prediction models}},
	author       = {Abdul Ali Bangash and Hareem Sahar and Abram Hindle and Karim Ali},
	year         = 2020,
	journal      = {Empirical Software Engineering, 25(6)}
}

@article{basili1996validation,
	title        = {{A validation of object-oriented design metrics as quality indicators}},
	author       = {V. R. Basili and L. C. Briand and W. L. Melo},
	year         = 1996,
	journal      = {IEEE Transactions on Software Engineering, 22(10), pp. 751-761}
}

@article{bavota2015impact,
	title        = {{The impact of API change- and fault-proneness on the user ratings of Android apps}},
	author       = {Gabriele Bavota and Mario Linares-Vasquez and Carlos Eduardo Bernal-Cardenas and Massimiliano Di Penta and Rocco Oliveto and Denys Poshyvanyk},
	year         = 2015,
	journal      = {IEEE Transactions on Software Engineering, 41(4), pp. 384-407}
}

@inproceedings{bird2009fair,
	title        = {{Fair and balanced? Bias in bug-fix datasets}},
	author       = {Christian Bird and Adrian Bachmann and Eirik Aune and John Duffy and Abraham Bernstein and Vladimir Filkov and Premkumar Devanbu},
	year         = 2009,
	booktitle    = {ESEC/FSE 2009, pp. 121-130}
}

@article{chidamber1994metrics,
	title        = {{A metrics suite for object oriented design}},
	author       = {Shyam R. Chidamber and Chris F. Kemerer},
	year         = 1994,
	journal      = {IEEE TSE, 20(6), pp. 476-493}
}

@inproceedings{dambros2010extensive,
	title        = {{An extensive comparison of bug prediction approaches}},
	author       = {Marco D'Ambros and Michele Lanza and Romain Robbes},
	year         = 2010,
	booktitle    = {MSR 2010, pp. 31-41}
}

@article{dinucci2018developer,
	title        = {{A developer centered bug prediction model}},
	author       = {Dario Di Nucci and Fabio Palomba and Giuseppe De Rosa and Gabriele Bavota and Rocco Oliveto and Andrea De Lucia},
	year         = 2018,
	journal      = {IEEE Transactions on Software Engineering, 44(1), pp. 5-24}
}

@article{ferenc2020automatically,
	title        = {{An automatically created novel bug dataset and its validation in bug prediction}},
	author       = {Rudolf Ferenc and Peter Gyimesi and Gabor Gyimesi and Zoltan Toth and Tibor Gyimothy},
	year         = 2020,
	journal      = {Journal of Systems and Software, 169}
}

@misc{fisher2020boeing,
	title        = {{Boeing Found Another Software Bug on the 737 Max}},
	author       = {Christine Fisher},
	year         = 2020,
	url          = {https://www.engadget.com/2020-02-06-boeing-737-max-software-bug.html},
	howpublished = {Web resource (engadget.com)}
}

@article{graves2000predicting,
	title        = {{Predicting fault incidence using software change history}},
	author       = {T. L. Graves and A. F. Karr and J. S. Marron and H. Siy},
	year         = 2000,
	journal      = {IEEE Transactions on Software Engineering, 26(7), pp. 653-661}
}

@inproceedings{kamei2016defect,
	title        = {{Defect prediction: Accomplishments and future challenges}},
	author       = {Yasutaka Kamei and Emad Shihab},
	year         = 2016,
	booktitle    = {SANER 2016, pp. 33-45}
}

@inproceedings{kim2006automatic,
	title        = {{Automatic identification of bug-introducing changes}},
	author       = {Sunghun Kim and Thomas Zimmermann and Kai Pan and E. James Whitehead Jr.},
	year         = 2006,
	booktitle    = {ASE 2006, pp. 81-90}
}

@inproceedings{kirinuki2014hey,
	title        = {{Hey! Are you committing tangled changes?}},
	author       = {Hiroyuki Kirinuki and Yoshiki Higo and Keisuke Hotta and Shinji Kusumoto},
	year         = 2014,
	booktitle    = {ICPC 2014, pp. 262-265}
}

@article{lanza2016tragedy,
	title        = {{The tragedy of defect prediction, prince of empirical software engineering research}},
	author       = {Michele Lanza and Andrea Mocci and Luca Ponzanelli},
	year         = 2016,
	journal      = {IEEE Software, 33(6), pp. 102-105}
}

@article{macbeth2011cliffs,
	title        = {{Cliff's delta calculator: A non-parametric effect size program for two groups of observations}},
	author       = {Guillermo Macbeth and Eugenia Razumiejczyk and Ruben Daniel Ledesma},
	year         = 2011,
	journal      = {Universitas Psychologica, 10(2), pp. 545-555}
}

@article{mccabe1976complexity,
	title        = {{A complexity measure}},
	author       = {T. J. McCabe},
	year         = 1976,
	journal      = {IEEE Transactions on Software Engineering, SE-2(4), pp. 308-320}
}

@article{mcknight2010mann,
	title        = {{Mann-Whitney U test}},
	author       = {Patrick E. McKnight and Julius Najab},
	year         = 2010,
	journal      = {Corsini Encyclopedia of Psychology, 1(1)}
}

@article{menzies2007data,
	title        = {{Data mining static code attributes to learn defect predictors}},
	author       = {T. Menzies and J. Greenwald and A. Frank},
	year         = 2007,
	journal      = {IEEE Transactions on Software Engineering, 33(1), pp. 2-13}
}

@article{mo2022exploratory,
	title        = {{An exploratory study of bug prediction at the method level}},
	author       = {Ran Mo and Shaozhi Wei and Qiong Feng and Zengyang Li},
	year         = 2022,
	journal      = {Information and Software Technology}
}

@inproceedings{moser2008analysis,
	title        = {{Analysis of the reliability of a subset of change metrics for defect prediction}},
	author       = {Raimund Moser and Witold Pedrycz and Giancarlo Succi},
	year         = 2008,
	booktitle    = {ESEM 2008, pp. 309-311}
}

@inproceedings{nagappan2005use,
	title        = {{Use of relative code churn measures to predict system defect density}},
	author       = {N. Nagappan and T. Ball},
	year         = 2005,
	booktitle    = {ICSE 2005, pp. 284-292}
}

@article{radjenovic2013software,
	title        = {{Software fault prediction metrics: A systematic literature review}},
	author       = {Danijel Radjenovic and Marjan Hericko and Richard Torkar and Ales Zivkovic},
	year         = 2013,
	journal      = {Information and Software Technology, 55(8), pp. 1397-1418}
}

@misc{scott2018report,
	title        = {{Report: Software Failure Caused \$1.7 Trillion in Financial Losses in 2017}},
	author       = {Matteson Scott},
	year         = 2018,
	url          = {https://www.techrepublic.com/article/report-software-failure-caused-1-7-trillion-in-financial-losses-in-2017/},
	howpublished = {Web resource (techrepublic.com)}
}

@article{shin2011evaluating,
	title        = {{Evaluating complexity, code churn, and developer activity metrics as indicators of software vulnerabilities}},
	author       = {Y. Shin and A. Meneely and L. Williams and J. A. Osborne},
	year         = 2011,
	journal      = {IEEE Transactions on Software Engineering, 37(6), pp. 772-787}
}

@inproceedings{shippey2016so,
	title        = {{So you need more method level datasets for your software defect prediction? Voila!}},
	author       = {Thomas Shippey and Tracy Hall and Steve Counsell and David Bowes},
	year         = 2016,
	booktitle    = {ESEM 2016}
}

@article{wan2020perceptions,
	title        = {{Perceptions, expectations, and challenges in defect prediction}},
	author       = {Zhiyuan Wan and Xin Xia and Ahmed E. Hassan and David Lo and Jianwei Yin and Xiaohu Yang},
	year         = 2020,
	journal      = {IEEE Transactions on Software Engineering, 46(11), pp. 1241-1266}
}

@inproceedings{wang2021continuous,
	title        = {{Continuous software bug prediction}},
	author       = {Song Wang and Junjie Wang and Jaechang Nam and Nachiappan Nagappan},
	year         = 2021,
	booktitle    = {ESEM 2021, Article 14}
}

@article{wang2022bugpre,
	title        = {{BugPre: An intelligent software version-to-version bug prediction system using graph convolutional neural networks}},
	author       = {Zixu Wang and Weiyuan Tong and Peng Li and Guixin Ye and Hao Chen and Xiaoqing Gong and Zhanyong Tang},
	year         = 2022,
	journal      = {Complex \& Intelligent Systems, 9(4)}
}

@article{wattanakriengkrai2022predicting,
	title        = {{Predicting defective lines using a model-agnostic technique}},
	author       = {S. Wattanakriengkrai and P. Thongtanunam and C. Tantithamthavorn and H. Hata and K. Matsumoto},
	year         = 2022,
	journal      = {IEEE Transactions on Software Engineering, 48(5), pp. 1480-1496}
}

@inproceedings{zimmermann2007predicting,
	title        = {{Predicting defects for Eclipse}},
	author       = {Thomas Zimmermann and Rahul Premraj and Andreas Zeller},
	year         = 2007,
	booktitle    = {PROMISE 2007}
}

@article{zhang2025qwen3embedding,
	title        = {{Qwen3 Embedding: Advancing Text Embedding and Reranking Through Foundation Models}},
	author       = {Yanzhao Zhang and Mingxin Li and Dingkun Long and Xin Zhang and Huan Lin and Baosong Yang and Pengjun Xie and An Yang and Dayiheng Liu and Junyang Lin and Fei Huang and Jingren Zhou},
	year         = 2025,
	journal      = {arXiv preprint arXiv:2506.05176},
	eprint       = {2506.05176},
	archiveprefix = {arXiv}
}

@inproceedings{chen2016xgboost,
	title        = {{XGBoost: A Scalable Tree Boosting System}},
	author       = {Tianqi Chen and Carlos Guestrin},
	year         = 2016,
	booktitle    = {KDD 2016, pp. 785-794},
	doi          = {10.1145/2939672.2939785}
}

@article{matthews1975comparison,
	title        = {{Comparison of the predicted and observed secondary structure of T4 phage lysozyme}},
	author       = {B. W. Matthews},
	year         = 1975,
	journal      = {Biochimica et Biophysica Acta (BBA) - Protein Structure, 405(2), pp. 442-451},
	doi          = {10.1016/0005-2795(75)90109-9}
}

@article{chicco2020advantages,
	title        = {{The advantages of the Matthews correlation coefficient (MCC) over F1 score and accuracy in binary classification evaluation}},
	author       = {Davide Chicco and Giuseppe Jurman},
	year         = 2020,
	journal      = {BMC Genomics, 21, Article 6},
	doi          = {10.1186/s12864-019-6413-7}
}

@article{lemaitre2017imbalanced,
	title        = {{Imbalanced-learn: A Python Toolbox to Tackle the Curse of Imbalanced Datasets in Machine Learning}},
	author       = {Guillaume Lema{\^i}tre and Fernando Nogueira and Christos K. Aridas},
	year         = 2017,
	journal      = {Journal of Machine Learning Research, 18(17), pp. 1-5}
}

@article{breiman2001random,
	title        = {{Random Forests}},
	author       = {Leo Breiman},
	year         = 2001,
	journal      = {Machine Learning, 45(1), pp. 5-32},
	doi          = {10.1023/A:1010933404324}
}

@article{pedregosa2011scikit,
	title        = {{Scikit-learn: Machine Learning in Python}},
	author       = {Fabian Pedregosa and others},
	year         = 2011,
	journal      = {Journal of Machine Learning Research},
	volume       = 12,
	pages        = {2825--2830}
}

@inproceedings{islam2025historyfinder,
	title        = {HistoryFinder: Advancing Method-Level Source Code History Generation with Accurate Oracles and Enhanced Algorithm},
	author       = {Islam, Shahidul and Aowal, Ashik and Uddin, Md Sharif and Chowdhury, Shaiful},
	year         = 2026,
	booktitle    = {ICSE}
}

@article{chawla2002smote,
	title        = {{SMOTE}: synthetic minority over-sampling technique},
	author       = {Chawla, Nitesh V and Bowyer, Kevin W and Hall, Lawrence O and Kegelmeyer, W Philip},
	year         = 2002,
	journal      = {Journal of artificial intelligence research},
	volume       = 16,
	pages        = {321--357}
}

@article{chowdhury2025good,
	title        = {The Good, the Bad, and the Monstrous: Predicting Highly Change-Prone Source Code Methods at Their Inception},
	author       = {Chowdhury, Shaiful},
	year         = 2025,
	journal      = {ACM TOSEM},
	publisher    = {ACM New York, NY},
	volume       = 34,
	number       = 7,
	pages        = {1--29}
}

@inproceedings{hess2004robust,
	title        = {Robust confidence intervals for effect sizes: A comparative study of Cohen’s d and Cliff’s delta under non-normality and heterogeneous variances},
	author       = {Hess, Melinda R and Kromrey, Jeffrey D},
	year         = 2004,
	booktitle    = {annual meeting of the American Educational Research Association},
	volume       = 1,
	organization = {Citeseer}
}

@inproceedings{kalliamvakou2014promises,
	title        = {{The Promises and Perils of Mining GitHub}},
	author       = {Eirini Kalliamvakou and Georgios Gousios and Kelly Blincoe and Leif Singer and Daniel M. German and Daniela Damian},
	year         = 2014,
	booktitle    = {MSR 2014, pp. 92-101},
	doi          = {10.1145/2597073.2597074}
}

@inproceedings{perez2018film,
	title        = {{FiLM}: Visual Reasoning with a General Conditioning Layer},
	author       = {Perez, Ethan and Strub, Florian and de Vries, Harm and Dumoulin, Vincent and Courville, Aaron},
	year         = 2018,
	booktitle    = {Proceedings of the AAAI Conference on Artificial Intelligence},
	volume       = 32,
	number       = 1
}

@inproceedings{vaswani2017attention,
	title        = {Attention Is All You Need},
	author       = {Vaswani, Ashish and Shazeer, Noam and Parmar, Niki and Uszkoreit, Jakob and Jones, Llion and Gomez, Aidan N. and Kaiser, {\L}ukasz and Polosukhin, Illia},
	year         = 2017,
	booktitle    = {Advances in Neural Information Processing Systems},
	volume       = 30
}

@inproceedings{arevalo2017gated,
	title        = {Gated Multimodal Units for Information Fusion},
	author       = {Arevalo, John and Solorio, Thamar and Montes-y-G{\'o}mez, Manuel and Gonz{\'a}lez, Fabio A.},
	year         = 2017,
	booktitle    = {ICLR Workshop}
}

@article{mcnemar1947note,
	title        = {Note on the sampling error of the difference between correlated proportions or percentages},
	author       = {McNemar, Quinn},
	year         = 1947,
	journal      = {Psychometrika},
	publisher    = {Springer},
	volume       = 12,
	number       = 2,
	pages        = {153--157}
}

@article{benjamini1995controlling,
	title        = {Controlling the false discovery rate: a practical and powerful approach to multiple testing},
	author       = {Benjamini, Yoav and Hochberg, Yosef},
	year         = 1995,
	journal      = {Journal of the Royal Statistical Society: Series B (Methodological)},
	publisher    = {Wiley Online Library},
	volume       = 57,
	number       = 1,
	pages        = {289--300}
}

@book{conover1999practical,
	title        = {Practical Nonparametric Statistics},
	author       = {Conover, William Jay},
	year         = 1999,
	publisher    = {John Wiley \& Sons},
	edition      = {3rd}
}

@article{erlikh2000leveraging,
	title        = {{Leveraging Legacy System Dollars for E-Business}},
	author       = {L. Erlikh},
	year         = 2000,
	journal      = {IT Professional, 2(3), pp. 17-23},
	doi          = {10.1109/6294.846201}
}

@inproceedings{alsolai_predicting_2018,
	title        = {{Predicting software maintainability in object-oriented systems using ensemble techniques}},
	author       = {H. Alsolai and M. Roper and D. Nassar},
	year         = 2018,
	booktitle    = {ICSME 2018, pp. 716-721}
}

@inproceedings{bell_does_2011,
	title        = {Does measuring code change improve fault prediction?},
	author       = {Bell, Robert M and Ostrand, Thomas J and Weyuker, Elaine J},
	year         = 2011,
	booktitle    = {7th international conference on predictive models in software engineering},
	pages        = {1--8}
}

@article{gil_correlation_2017,
	title        = {On the Correlation between Size and Metric Validity},
	author       = {Gil, Yossi and Lalouche, Gal},
	year         = 2017,
	journal      = {Empirical Software Engineering},
	volume       = 22,
	pages        = {1--27}
}

@inproceedings{sun_boosting_2025,
	title        = {Boosting {{Code-line-level Defect Prediction}} with {{Spectrum Information}} and {{Causality Analysis}}},
	author       = {Sun, Shiyu and Li, Yanhui and Chen, Lin and Zhou, Yuming and Zhao, Jianhua},
	year         = 2025,
	booktitle    = {ICSE},
	pages        = {776--776}
}

@article{yin_line-level_2025,
	title        = {Line-{{Level Defect Prediction}} by {{Capturing Code Contexts With Graph Convolutional Networks}}},
	author       = {Yin, Shouyu and Guo, Shikai and Li, Hui and Li, Chenchen and Chen, Rong and Li, Xiaochen and Jiang, He},
	year         = 2025,
	journal      = {IEEE TSE},
	volume       = 51,
	number       = 1,
	pages        = {172--191}
}

@article{zhou2010ability,
	title        = {{On the ability of complexity metrics to predict fault-prone classes in object-oriented systems}},
	author       = {Yuming Zhou and Baowen Xu and Hareton Leung},
	year         = 2010,
	journal      = {Journal of Systems and Software, 83(4), pp. 660-674}
}

@inproceedings{aladics2021bug,
	title        = {Bug prediction using source code embedding based on Doc2Vec},
	author       = {Aladics, Tam{\'a}s and J{\'a}sz, Judit and Ferenc, Rudolf},
	year         = 2021,
	booktitle    = {International Conference on Computational Science and Its Applications},
	pages        = {382--397},
}

@article{qu2021evaluating,
	title        = {Evaluating network embedding techniques’ performances in software bug prediction},
	author       = {Qu, Yu and Yin, Heng},
	year         = 2021,
	journal      = {Empirical Software Engineering},
	publisher    = {Springer},
	volume       = 26,
	number       = 4,
	pages        = 60
}

@inproceedings{huo2018learning,
	title        = {Learning semantic features for software defect prediction by code comments embedding},
	author       = {Huo, Xuan and Yang, Yang and Li, Ming and Zhan, De-Chuan},
	year         = 2018,
	booktitle    = {2018 IEEE ICDM},
	pages        = {1049--1054},
	organization = {IEEE}
}

@article{zhao2025empirical,
	title        = {An empirical study of best practices for code pre-trained models on software engineering classification tasks},
	author       = {Zhao, Yu and Gong, Lina and Yu, Yaoshen and Huang, Zhiqiu and Wei, Mingqiang},
	year         = 2025,
	journal      = {Expert Systems with Applications},
	publisher    = {Elsevier},
	volume       = 272,
	pages        = 126762
}

@article{agarwal2025gpt,
	title        = {gpt-oss-120b \& gpt-oss-20b model card},
	author       = {Agarwal, Sandhini and Ahmad, Lama and Ai, Jason and Altman, Sam and Applebaum, Andy and Arbus, Edwin and Arora, Rahul K and Bai, Yu and Baker, Bowen and Bao, Haiming and others},
	year         = 2025,
	journal      = {arXiv preprint arXiv:2508.10925}
}

@article{paszke2019pytorch,
	title        = {Pytorch: An imperative style, high-performance deep learning library},
	author       = {Paszke, Adam and Gross, Sam and Massa, Francisco and Lerer, Adam and Bradbury, James and Chanan, Gregory and Killeen, Trevor and Lin, Zeming and Gimelshein, Natalia and Antiga, Luca and others},
	year         = 2019,
	journal      = {Advances in neural information processing systems},
	volume       = 32
}

@inproceedings{ni2022best,
	title        = {The best of both worlds: integrating semantic features with expert features for defect prediction and localization},
	author       = {Ni, Chao and Wang, Wei and Yang, Kaiwen and Xia, Xin and Liu, Kui and Lo, David},
	year         = 2022,
	booktitle    = {ESEC/FSE},
	pages        = {672--683}
}

@article{chowdhury2019greenscaler,
	title        = {{GreenScaler: Training software energy models with automatic test generation}},
	author       = {Shaiful Chowdhury and Stephanie Borle and Stephen Romansky and Abram Hindle},
	year         = 2019,
	journal      = {Empirical Software Engineering, 24(4), pp. 1649-1692}
}

@article{chowdhury2018exploratory,
	title        = {{An exploratory study on assessing the energy impact of logging on Android applications}},
	author       = {Shaiful Chowdhury and Silvia Di Nardo and Abram Hindle and Zhen Ming Jack Jiang},
	year         = 2018,
	journal      = {EMSE, 23(3), pp. 1422-1456}
}

@article{chowdhury2022revisiting,
	title        = {{Revisiting the debate: Are code metrics useful for measuring maintenance effort?}},
	author       = {Shaiful Chowdhury and Reid Holmes and Andy Zaidman and Rick Kazman},
	year         = 2022,
	journal      = {Empirical Software Engineering, 27(6), Article 31}
}

@inproceedings{chowdhury2022method,
	title        = {{An empirical study on maintainable method size in Java}},
	author       = {Shaiful Chowdhury and Gias Uddin and Reid Holmes},
	year         = 2022,
	booktitle    = {MSR 2022, pp. 252-264}
}

@article{gyimothy2005empirical,
	title        = {{Empirical validation of object-oriented metrics on open source software for fault prediction}},
	author       = {T. Gyimothy and R. Ferenc and I. Siket},
	year         = 2005,
	journal      = {IEEE Transactions on Software Engineering, 31(10), pp. 897-910}
}

@inproceedings{landman2014empirical,
	title        = {{Empirical analysis of the relationship between CC and SLOC in a large corpus of Java methods}},
	author       = {D. Landman and A. Serebrenik and J. Vinju},
	year         = 2014,
	booktitle    = {ICSME 2014, pp. 221-230}
}

@inproceedings{nagappan2006mining,
	title        = {{Mining metrics to predict component failures}},
	author       = {Nachiappan Nagappan and Thomas Ball and Andreas Zeller},
	year         = 2006,
	booktitle    = {ICSE 2006, pp. 452-461}
}

@inproceedings{servant2017fuzzy,
	title        = {{Fuzzy fine-grained code-history analysis}},
	author       = {Francisco Servant and James A. Jones},
	year         = 2017,
	booktitle    = {ICSE 2017, pp. 746-757}
}

@article{shivaji2012reducing,
	title        = {{Reducing features to improve code change-based bug prediction}},
	author       = {Shivkumar Shivaji and E. James Whitehead and Ram Akella and Sunghun Kim},
	year         = 2012,
	journal      = {IEEE Transactions on Software Engineering, 39(4), pp. 552-569}
}

@inproceedings{spadini2018relation,
	title        = {{On the relation of test smells to software code quality}},
	author       = {D. Spadini and F. Palomba and A. Zaidman and M. Bruntink and A. Bacchelli},
	year         = 2018,
	booktitle    = {ICSME 2018, pp. 1-12}
}

@inproceedings{steidl2014incremental,
	title        = {{Incremental origin analysis of source code files}},
	author       = {Daniela Steidl and Benjamin Hummel and Elmar Juergens},
	year         = 2014,
	booktitle    = {MSR 2014, pp. 42-51}
}


\end{document}